\documentclass[arxiv]{qame-paper}

\usepackage{array,tabularx,booktabs,threeparttable,multirow}
\usepackage{bm}
\usepackage{pifont}
\usepackage{fancyvrb}
\usepackage[authoryear,round]{natbib}

\makeatletter
\newcommand\code{\bgroup\@makeother\_\@makeother\~\@makeother\$\@codex}
\def\@codex#1{{\normalfont\ttfamily\hyphenchar\font=-1 #1}\egroup}
\makeatother
\let\proglang=\textsf
\newcommand{\pkg}[1]{\textbf{#1}}
\newcommand{\doi}[1]{\href{https://doi.org/#1}{\normalfont\texttt{doi:#1}}}
\DefineVerbatimEnvironment{Sinput}{Verbatim}{fontshape=sl}
\DefineVerbatimEnvironment{Soutput}{Verbatim}{}
\DefineVerbatimEnvironment{Code}{Verbatim}{}

\newcommand{\fct}[1]{\code{#1()}}

\begin{document}

\maketitle

\begin{abstract}
Using natural language to drive data analysis is an old idea, but large language models (LLMs) have made it suddenly ubiquitous. A widely observed and concerning workflow has users upload a dataset to ChatGPT and ask for an analysis; the model generates and executes code on a remote virtual machine, producing results that are difficult to verify, difficult to reproduce, and incompatible with data-privacy requirements. This paper presents a different approach: \emph{chat-first data analytics}. It rests on three principles: First, interpretation and computation are separate. Second, methods are pre-validated, not generated. Third, only metadata and aggregates are transmitted, never the dataset itself. The LLM interprets the user's intent and selects tools; pre-implemented, validated methods compute the results. \pkg{prompt2analytics} implements this approach as an econometrics and data analytics library in pure \proglang{Rust}, exposed through the Model Context Protocol~(MCP) for integration with LLMs. The library exposes 143 statistical and econometric methods through the chat interface (such as regression, panel data, and time series), of which the core estimators and tests are validated against established \proglang{R} packages (475 entries pinned to \proglang{R} reference cases).
We run an end-to-end evaluation of the deployed system through its web interface. It completes 95.8\% of scored steps with perfect context retention across conversations. An additional single-turn benchmark over six models and 96~prompts shows that tool selection, parameter extraction, and numerical correctness can be achieved even by small models. A 3B-parameter model scores 84\%, nine points below the best cloud model and within about five points of the next two. Fully private usage of \pkg{prompt2analytics} on modern consumer hardware is thus possible and practical.
\end{abstract}



\section{Introduction} \label{sec:intro}

The idea of talking to a computer to analyze data is not new. Early implementations have focused on databases \citep{Woods:1973, Codd:1974}, and since then, essentially every generation of statistical software has in some way attempted to lower the barrier between a user's analytical intent and the corresponding software commands. What \emph{is} new this time is that the idea suddenly works well enough to be everywhere. For example, ChatGPT reached 100 million users within two months of its launch in late 2022~\citep{Hu:2023}, and uploading a dataset and typing a request like ``compare last quarter's sales by region'' has since become a normal use of such LLM-based tools: ChatGPT analyzes uploaded files by writing and running \proglang{Python} code~\citep{OpenAI:2024}, data-analysis requests account for 0.4\% of the roughly 2.5 billion messages it receives per day (i.e., roughly ten million a day~\citep{Chatterji+etal:2025}) and researchers are evaluating this approach against SAS, SPSS, and \proglang{R}~\citep{Huang+etal:2024}. In under two years, the idea of a conversational interface to data analysis has gone from research curiosity to something like a mass-market product.

The results are concerning, at least in part. Consumer-facing AI tools like ChatGPT, Claude, and Gemini generate a \proglang{Python} script and execute it on a remote virtual machine. Thus, the user's data now is partly stored on a third-party server they do not control. Even when users copy generated code back to their own machine, the problems persist: generated code may compute the wrong quantity without raising an error, and the same prompt yields different code as models update, thus making results irreproducible. Section~\ref{sec:defining} examines these failure modes in detail.

The core idea of natural language as an interface is sound. The architecture is rather not.\footnote{We do not claim that data analysis is the main purpose of ChatGPT and similar applications; however, it has become a widely adopted use case making the architectural limitations rather problematic when used broadly without restrictions (see, for example,  OpenAI's prominent integration of a data analysis mode).} The problems outlined above are not inherent to conversational data analysis per se; they come from a specific design choice: delegating the orchestration of data analysis computation to generated code. Typically, the generated script loads methods from known/established libraries (such as \pkg{statsmodels}, \pkg{pandas}). Thus, the underlying algorithms are, of course, fine. But, the model must still select the right method, pass the correct parameters, and assemble the pipeline (the \emph{orchestration}) without silent errors, and without any built-in safeguard that it has done so correctly. This paper describes an alternative approach we call \emph{chat-first data analytics}, built on three principles:

\begin{enumerate}
  \item \textbf{Separation of interpretation and computation.} The language model selects methods and extracts parameters from natural language; the pre-implemented, validated algorithms/methods perform the actual computing.
  \item \textbf{Tools are pre-built and validated, not assembled per request.} Generated code usually calls sound libraries too; the difference is that here the entire tool (i.e., method, parameters, and execution) is implemented and validated once, rather than reassembled (and potentially miswired) on each request.
  \item \textbf{Data stays local, data structure is communicated.} Only a compact schema, including column names, data types, summary statistics (ranges, null rates, category counts), and (up to the user) a few example values per column is sent to the LLM. But not the dataset. For complete privacy a local deployment with smaller LLMs can be used.
\end{enumerate}

These principles address each of the concerns directly. The correctness of the method used follows from invoking pre-validated tools. Privacy is protected by keeping data on the user's machine. Reproducibility is achieved at the level of the specific tool usage: the same tool call on the same data always produces identical results. The LLM's stochasticity can, of course, affect the interpretation part, including which method and parameters it selects. But, the computation that follows once a tool is chosen is not affected.

The target users are data science practitioners, academic researchers, and analysts who know what analysis they want and would rather focus on the analysis itself than on writing and debugging code: For example, graduate students running standard econometric models for the first time, applied researchers iterating on specifications during exploratory work, and data analysts in organizations where privacy regulations do not allow ChatGPT-like cloud processing. Users already proficient in the ordinary analytics stack such as \proglang{R} or \proglang{Stata} can benefit from the approach proposed here with faster iteration on routine tasks and the local privacy guarantee. For less experienced users, it lowers the barrier to correctly specified analyses. However, importantly, statistical/methodological literacy is still necessary to interpret results (an aspect we will take up again in Section~\ref{sec:defining}).

This paper presents \pkg{prompt2analytics} (\pkg{p2a}), an implementation of chat-first data analytics. The software includes an econometrics and data analytics library in pure \proglang{Rust}\footnote{We have chosen \proglang{Rust} for its memory safety without garbage collection, which enables predictable performance and straightforward compilation to single-binary deployments, see below for more details.},  exposed through the Model Context Protocol (MCP) for integration with LLMs. The implementation includes a variety of frequently used econometrics/statistics methods, for example, ordinary least squares (OLS) with robust standard errors, panel data models with fixed effects (FE) and random effects (RE), instrumental variables (IV), difference-in-differences (DiD), discrete choice and time series. In total, \pkg{p2a} offers 143 methods reachable from the chat interface. We validate the implemented methods both by Monte Carlo simulation of key statistical properties as well as by numerical comparison with established \proglang{R} packages.\footnote{Specifically, we run a method on the same data as a reference \proglang{R} implementation and require the results to numerically be close within a sample-size-dependent tolerance. Reference implementations include base \proglang{R}'s \fct{lm} with \pkg{sandwich} \citep{Zeileis:2004} for OLS, \pkg{plm} \citep{Croissant+Millo:2008} and \pkg{fixest} \citep{Berge+etal:2026} for panel data, \fct{glm} for discrete choice, and \pkg{forecast} \citep{Hyndman+Khandakar:2008} for time series; the full set of packages and tolerances is given in Supplementary Appendix~\ref*{app:validation-tolerances}. In version 0.7.1, 1{,}458 of the 1{,}632 validation tests compare against such an \proglang{R} reference case (475 entries of the validation registry); the others check statistical properties or recover the parameters of known data-generating processes.}

\pkg{prompt2analytics}~0.7.1, the version described in this paper, is available as open-source software under a dual MIT/Apache-2.0 license at \url{https://github.com/umatter/prompt2analytics}. A hosted demo of the web interface is available at \url{https://p2a.qamelab.org} for evaluation without local installation; visitors supply their own LLM API key in the browser, and the key is never stored server-side. Note that the demo tracks the latest release, which may be newer than the version we describe here in the paper. Importantly, the validation, Monte Carlo, and benchmark results reported here in the paper were generated with the pinned version above; the LLM evaluation (Section~\ref{sec:evaluation}) was run with version 0.7.2, whose chat system prompt was revised; it exposes the same tools under the same names (Section~\ref{sec:evaluation} notes what differs). Replication materials (including all 96 evaluation prompts, benchmark scripts for both \proglang{R} and \proglang{Rust}, the Monte Carlo validation pipeline, and raw evaluation results) accompany this article as supplementary materials. Supplementary Appendix~\ref*{app:reproducibility} provides reproduction instructions.

The remainder of the paper is organized as follows. Section~\ref{sec:defining} motivates chat-first analytics by examining the failure modes of current approaches and situating the three principles within existing work. Section~\ref{sec:tools} describes the software implementation. Section~\ref{sec:examples} demonstrates the system through worked examples including iterative multi-step workflows. Section~\ref{sec:evaluation} evaluates tool selection accuracy and numerical correctness. Section~\ref{sec:deployment} presents performance benchmarks and local deployment configurations, and Section~\ref{sec:discussion} discusses limitations and future directions.


\section{Background and design principles} \label{sec:defining}

The introduction identified three concerns with using language models for data analysis: correctness, privacy, and reproducibility. This section examines these concerns more carefully, then states the three principles that define chat-first analytics.

\subsection{How LLM-assisted analysis goes wrong}

The appeal of typing ``regress wages on education with robust standard errors'' into ChatGPT is obvious. The problems are less visible.

First, \emph{correctness and auditability.} LLM-generated code might run through without an error but compute the wrong quantity. When a user mentions ``clustered standard errors'', the generated code might actually use heteroskedasticity-robust errors instead; alternatively, a panel model might omit entity fixed effects, or a difference-in-differences specification might use the wrong interaction term. Although the code might return plausible-looking output, the user has no way to detect the error without the expertise that would have let them write the code themselves (or at least know the libraries used in the code well enough). This situation is an instance of the general concern formalized by \citet{Ludwig+Mullainathan+Rambachan:2025}, that LLM output entering empirical research can only be trusted where it can be validated against a clearly defined benchmark. The problem comes from opacity: when the LLM generates 30 lines of \proglang{Python} code on the spot to answer a statistical question, actually understanding what was computed might require reading and auditing those 30 lines. The valid concern is that the user who could not write the code cannot audit it either. Moreover, in practice, the user who did not spend time to write it does also not necessarily spend the time required to review it. Enterprise text-to-\proglang{SQL} deployments report the same issue: ambiguous questions admit multiple valid \proglang{SQL} interpretations~\citep{Floratou+etal:2024, Renggli+Ilyas+Rekatsinas:2025}, and a user who cannot read the generated query cannot tell which interpretation was executed.

Second, \emph{privacy.} Code-generation systems require the data. When a user asks ChatGPT to analyze a dataset, the data are uploaded to the LLM-provider's servers with rather unclear data privacy policies. For survey responses, health records, personnel data, or any dataset subject to privacy regulations, this may be unacceptable. Even when LLM providers promise not to store the data, the fact of submitting the data may anyway go against institutional or regulatory guidelines.

Third, \emph{reproducibility.} The same prompt sent to the same model on different days may produce different code. Models are updated, fine-tuned, and retrained. The generated \proglang{Python} script that worked in January may not be what the model produces in March. ChatGPT-like conversational analytics sessions are ephemeral, that is, unless the user manually saves the generated code, the analysis cannot be reproduced. This contradicts a basic requirement of scientific work.

There is a connection between these three problems: Silent errors arise because the LLM controls not just \emph{what} to compute but \emph{how} the computation is put together (including variable selection, data reshaping, and option passing). Even when the underlying library calls are correct, this glue logic is generated again and again for each request and remains opaque, buried in code the user must audit. Privacy concerns arise because computation and data must be co-located on the provider's servers. Reproducibility is far from guaranteed because the generated code is a function of the model's current state. 

\subsection{Three principles} \label{sec:principles}

Chat-first data analytics addresses these problems through three principles. ``Chat-first'' means that natural language conversation is the primary focus of an analytics workflow. Therefore, tool schemas are designed to be easily read/understood by LLMs, error messages are phrased for conversational (chat) context, and default parameters are chosen so that typical requests need minimal specification (a user does not need to know how specific parameters of a method are called in our implementation).\footnote{Importantly, it does not mean ``chat-only'': \pkg{prompt2analytics} also provides a CLI that invokes the same methods directly (Section~\ref{sec:tools}), and every tool call maps to a public \proglang{Rust} function usable without any LLM. Yet, the conversational interface is the primary design target.} 

\subsubsection{Principle 1: Separate interpretation from computation}

The LLM first decides \emph{what} to compute; validated pre-implemented software defines \emph{how}. Consider the situation where a user asks to ``estimate the effect of education on wages, controlling for experience, with robust standard errors.'' The LLM's job is then to recognize that this requires OLS with HC1 standard errors, identify the column names, and generate the right structured tool call. The actual matrix algebra (forming $(\bm{X}'\bm{X})^{-1}\bm{X}'\bm{y}$, computing the HC1 sandwich estimator) is performed by pre-implemented code that the LLM cannot modify.

This division of labor plays to each component's strengths. LLMs are typically good enough at understanding intent, resolving ambiguity, and mapping natural language to structured specifications. They can also generate correct code much of the time. But they offer no guarantee that they have done so, and no mechanism for the user to verify correctness short of reading the code. Separation sidesteps this problem entirely: the model never produces code at all. Wrong parameter extraction remains possible (Section~\ref{sec:evaluation}), but errors are less likely: the model selects from a fixed schema rather than generating arbitrary code.

The idea has precedent in text-to-\proglang{SQL} systems~\citep{Yu+etal:2018, Li+etal:2024}, where a language model translates natural language into structured database queries executed by a \proglang{SQL} engine. We extend this pattern from data retrieval to statistical computation.

\subsubsection{Principle 2: Pre-validate the whole tool, not per-request glue code}

Correctness is established once for the entire tool, including not just the algorithm but the logic around it as well. And, it does not need to be reassembled again and again with each request. When \pkg{prompt2analytics} runs OLS, it uses the same \proglang{Rust} function every time\footnote{A function validated against \proglang{R}'s \fct{lm} on the Longley dataset to about 14 significant digits (see Section~\ref{sec:evaluation} for details).}. Of course, an LLM-generated script would also call a trusted function like \fct{lm}. The underlying library is not the problem. The problem is the ad-hoc code \emph{around} the library call: selecting variables, reshaping data, passing options, and post-processing output. In the code-generation approach, this glue code is generated again and again each time and should be audited each time. In the pre-validated approach, it is part of the tested implementation and never changes.

This principle also helps to solve the reproducibility problem. Using the same method with the same data repeatedly produces identical results, regardless of when it is run or which LLM is used (i.e., which LLM selected the method). The stochastic element of the LLM affects only interpretation (which tool to call, how to explain the output), never computation. Two users who phrase the same analysis differently may get different tool calls, but once the tool is selected and parameters specified, the result is deterministic.

An obvious question is why not wrap existing \proglang{R} or \proglang{Python} packages rather than re-implement methods in \proglang{Rust}. Three practical considerations motivated our choice of a unified implementation. First, \emph{standardization}: a single library can provide every method through a uniform API (i.e., identical column-based calling convention, error types, and result structures). And that API maps cleanly to tool schemas LLMs easily understand. Wrapping heterogeneous packages (many with their idiosyncratic formula syntax, option names, and output format) would almost certainly require per-package glue code that is itself a source of bugs. Second, \emph{dependency management}: covering 200+ methods via existing packages would require dozens of package dependencies with their own version constraints, system library requirements, and breaking changes across releases. A maintenance burden that grows combinatorially. A self-contained implementation eliminates this almost entirely. Third, \emph{deployment}: a single compiled binary with no runtime dependencies is straightforward to distribute and run on any platform. This can become particularly important for the local-first deployment model described in Principle~3. Importantly, we don't mean to suggest that existing packages are inadequate. Quite the contrary, we validate against them precisely because they are the reference standard (Section~\ref{sec:evaluation}).

\subsubsection{Principle 3: Keep data local; transmit structure}

In order to ``work on a dataset'', the LLM sees a compact description of the data. The shared information includes column names, data types, summary statistics (ranges, null rates, category counts), as well as a few example values per column. It does not receive the full dataset. For example, consider a dataset of 100k salary records. In simple terms, what is shown as metadata to the LLM then looks like this: ``columns: employee\_id (int), salary (float, range 28,000--185,000), department (string, e.g., Sales, Engineering, HR; 12 unique values), years\_experience (float, e.g., 2.1, 12.3, 27.8; range 0.5--35.2).'' Then, the statistical computations are run on the user's machine. In the end, only aggregated results (such as coefficients, standard errors, test statistics) are sent back to the LLM for interpretation.

We do not consider this a definitional requirement for a chat-first analytics architecture---a cloud-based system in line with Principles~1 and~2 would still qualify. But, we consider data locality essential for the use cases that motivate this work. 

For even more privacy, the LLM itself can be run locally. Open-source models deployed via Ollama~\citep{Ollama} do not need any external network communication to properly function in this context. Our evaluation (Section~\ref{sec:evaluation}) shows that even a 3-billion-parameter model performs well in selecting the right methods, making a fully local deployment practical on consumer hardware. Given the rapid improvement in small open-source models, this lower bound is likely to rise considerably in the near term.\footnote{At the time of writing this section (mid-2026), open-weight models of 8 billion parameters can already be trained to perform well on tool selection and parameter extraction~\citep{Liu+etal:2025:ToolACE}, and progress on these tasks is tracked continuously by the research community and is expected to further improve rather rapidly (see, e.g., the Berkeley Function Calling Leaderboard~\citep{Patil+etal:2025}).}

Taken together, the detailed three principles address the three concerns we have identified above: Separation and pre-validation reduce the risk of semantic errors and make it easier to audit the analytics workflow. That is, the LLM never generates code, and the user inspects a structured tool call rather than 30 lines of ad-hoc generated code. Moreover, pre-validation also makes it easier for reproducibility because the same method with the same data will always produce the same result. Finally, keeping raw data on the user's machine protects privacy.

\subsection{Relationship to existing ideas}

Chat-first analytics applies established techniques to a new domain. Tool-augmented language models~\citep{Schick+etal:2023, Yao+etal:2023} can reliably select and invoke external tools when provided with appropriate schemas~\citep{Qu+etal:2025, Liu+etal:2025:ToolACE}. The Model Context Protocol (MCP)~\citep{MCP:2024} defines a standard for how LLMs can find and use tools, providing an important communication layer between interpretation of the user's input (prompt) and the tool use for statistical computation.\footnote{MCP focuses on model-to-tool integration. Complementary protocols address agent-to-agent communication: Google's Agent2Agent (A2A) protocol~\citep{A2A:2025} and IBM's Agent Communication Protocol (ACP)~\citep{ACP:2025}, which merged under Linux Foundation governance in 2025. For single-agent tool usage (i.e., the pattern used here), MCP is to the best of our knowledge still the dominant standard, with adoption by many leading LLM providers like OpenAI, Microsoft, and Anthropic.}

The interface innovation has precedents in three strands of work. First, \emph{formula notation and domain-specific languages}: the Wilkinson-Rogers formula notation~\citep{Wilkinson+Rogers:1973} simplified model specification in the 1970s; \citet{Chambers+Hastie:1992} extended it in \proglang{S}~\citep{Chambers:1998}, from where it passed into \proglang{R}~\citep{Ihaka+Gentleman:1996}; and probabilistic programming languages like Stan~\citep{Carpenter+etal:2017} apply the DSL pattern to Bayesian inference. Second, \emph{natural language interfaces to data systems}: LUNAR~\citep{Woods:1973} demonstrated feasibility for natural-language-querying of databases. Subsequently, the text-to-\proglang{SQL} paradigm, driven by benchmarks like Spider~\citep{Yu+etal:2018}, has produced substantial improvements in translating natural language to structured queries~\citep{Li+etal:2024}. We extend this pattern from data retrieval to statistical computation. Third, \emph{automated machine learning}: Auto-sklearn~\citep{Feurer+etal:2015} and H2O AutoML~\citep{LeDell+Poirier:2020} automate model selection through algorithmic search, and recent work integrates LLMs into the pipeline~\citep{Hollmann+etal:2023}. AutoML optimizes for prediction; chat-first analytics interprets user intent across prediction, causal inference, hypothesis testing, and description.

Several systems have explored LLM-assisted data analysis, but with a code-generation architecture. \citet{Hong+etal:2024} present a ``Data Interpreter'' that generates and executes \proglang{Python} code. \citet{Chen+etal:2025} develop an ``Econometrics AI Agent'' that augments code generation with domain knowledge. \citet{Sun+etal:2025:LAMBDA} describe an agent that orchestrates generated code across analysis stages. All three generate code rather than invoking pre-validated implementations. Table~\ref{tab:system-comparison} summarizes these differences.

Similar approaches are being explored in production tooling for statistical computing. For example, in the \proglang{R} ecosystem, Posit's \pkg{ellmer} package~\citep{ellmer} provides infrastructure for the tool-calling pattern this paper advocates, letting developers register existing, tested \proglang{R} functions as tools a language model can invoke. Posit's end-user applications occupy intermediate points between free-form code generation and pre-validated tools: \pkg{querychat}~\citep{querychat} constrains the model to \proglang{SQL} that is executed against a sandboxed local DuckDB instance and displayed for inspection, while the analytics assistant in the Positron IDE~\citep{PositAssistant:2026} writes \proglang{R} or \proglang{Python} code that executes in the user's local session. Local execution addresses data residency, and constrained, visible queries improve auditability; in both cases, however, correctness still rests on code generated anew for each request rather than on pre-validated implementations.

\begin{table}[htbp]
\centering
{\small
\begin{tabular}{@{}lp{2.5cm}p{2.4cm}p{2.4cm}p{2.4cm}@{}}
\toprule
 & \pkg{p2a} & Econ.\ AI & Data Interpr. & LAMBDA \\
\midrule
LLM role & Tool selection & Enhanced code gen & Code gen + exec & Agent orchestration \\
Computation & Pre-validated & LLM-generated & LLM-generated & LLM-generated \\
Validated vs.\ reference & Yes (vs.\ R) & No & No & No \\
Method flexibility & Fixed library (${\sim}200$ methods) & Any \proglang{Python} method & Any \proglang{Python} method & Any \proglang{Python} method \\
Extensibility & Requires \proglang{Rust} impl. & Extends with model & Extends with model & Extends with model \\
\bottomrule
\end{tabular}}
\caption{Comparison with code-generation approaches. Econ.\ AI =
Econometrics AI Agent~\citep{Chen+etal:2025}; Data Interpr.\ = Data
Interpreter~\citep{Hong+etal:2024}; LAMBDA~\citep{Sun+etal:2025:LAMBDA}.
Code-generation systems offer unlimited method flexibility at the cost of
unvalidated computation; \pkg{p2a} constrains coverage to ensure
correctness. Data Interpreter and the Econometrics AI Agent route some
computations through internal \proglang{Python} tool libraries, but neither
validates those implementations against reference statistical software to
a numerical tolerance.}
\label{tab:system-comparison}
\end{table}

There are three important limitations of the approach, which, in our view, cannot be fixed by better engineering. First, statistical expertise by the users is still required: chat-first analytics assists with method selection and execution, not with choosing the right research design or nailing causal identification. For example, a user's prompt ``estimate the effect of X on Y'' will trigger a regression method. But, the responsibility to assess whether their identification strategy supports their claims is still with the users.

Second, as in any conversational interface, method selection is imperfect. Tool selection works well on curated prompts (Section~\ref{sec:evaluation}), but users should verify that the system understood their request correctly. This is particularly the case for ambiguous specifications where multiple methods could apply.

Third, when a user requests a method outside the implemented set, the LLM could silently map the request to the closest available alternative rather than reporting unavailability. That is, it can happen that the system runs the wrong method. To a certain degree, the structured tool schema, which makes the selected method visible to the user (i.e., a substitution is surfaced for inspection rather than buried in generated code), reduces this risk. Yet, users must still verify that the selected method matches their intent.\footnote{This limitation will diminish as the library grows. The current implementation covers close to 200 methods after roughly one year of development; extending coverage to additional methods is straightforward within the existing architecture.}

Thus, overall, chat-first analytics should be seen as a useful tool, not as an autonomous analyst. This also means that users should verify tool selection, check extracted parameters, and use their domain knowledge to interpret results properly. That is, the same discipline is required as when using any statistical software without LLMs, and/or collaborating with human research assistants that write code for you.


\section[The software: prompt2analytics (p2a)]{The software: \pkg{prompt2analytics} (\pkg{p2a})} \label{sec:tools}

\pkg{prompt2analytics} implements the three principles defined in Section~\ref{sec:defining}. In this section, we describe the software architecture, the implemented methods, and the communication flow that connects natural language requests to statistical computation.

\subsection{Architecture}

\begin{figure}[htbp]
\centering
\includegraphics[width=\textwidth]{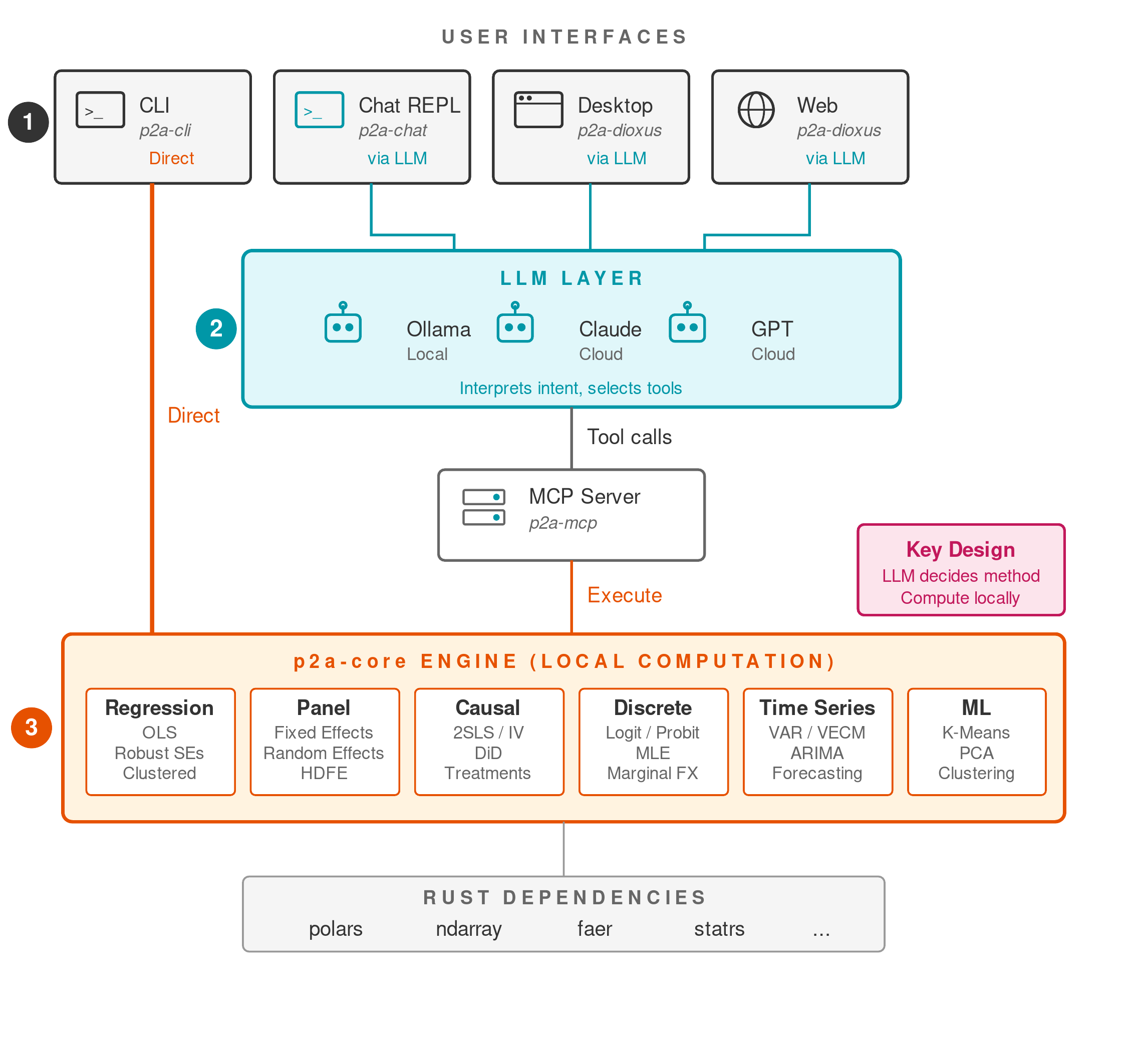}
\caption{Software architecture of \pkg{prompt2analytics}.
\textcircled{\raisebox{-0.5pt}{\scriptsize 1}}~Users interact via
terminal CLI, chat REPL, desktop app, or browser.
\textcircled{\raisebox{-0.5pt}{\scriptsize 2}}~An LLM interprets
the request and selects tools via the MCP server.
\textcircled{\raisebox{-0.5pt}{\scriptsize 3}}~All computation
executes locally in \pkg{p2a-core}; the CLI also accesses the
engine directly (orange path).}
\label{fig:architecture}
\end{figure}

The software is organized as a \proglang{Rust} workspace with four crates (Figure~\ref{fig:architecture}). The heart of \pkg{p2a} is the \pkg{p2a-core} component, which implements all statistical methods in pure \proglang{Rust}. All estimators are implemented following the same basic principles using \pkg{ndarray} and \pkg{faer} for linear algebra and matrix operations. The methods implemented are primarily standard econometric procedures as described in \citet{Wooldridge:2010} and \citet{Cameron+Trivedi:2005} for regression and robust standard errors, \citet{Baltagi:2013} for panel data, \citet{Hamilton:1994} for time series, and \citet{Greene:2018} for maximum likelihood estimation of discrete choice models. An optional \code{cuda} feature flag enables GPU acceleration for compute-intensive operations on NVIDIA hardware (Section~\ref{sec:deployment}).\footnote{The GPU code paths were developed and evaluated on an NVIDIA DGX~Spark (Grace Blackwell, 128~GB unified memory); measured speedups are reported in Table~\ref{tab:gpu-ops}.} On the user side, the tool offers three different access paths (each is one crate): 1) \pkg{p2a-cli} produces a standalone \code{p2a} binary with hierarchical subcommands organized by analytical domain (can be directly used as a command-line interface in the terminal). 2) \pkg{p2a-mcp} runs a Model Context Protocol server which exposes tools for the LLM integration (either via stdio, HTTP, or WebSocket). And 3) \pkg{p2a-dioxus} provides a cross-platform graphical interface using \pkg{Dioxus}~\citep{Dioxus}, a \proglang{Rust} framework that compiles to WebAssembly for browser deployment, native desktop applications, and mobile apps from a single codebase. All three depend on \pkg{p2a-core} for the core functionality (statistical computations). Thus, a user will get the same numerical results independent of the interface they use.

The primary interface is conversational. Through the \pkg{Dioxus} web or desktop application (or any MCP-compatible client such as Claude Desktop), a user types:

\begin{Sinput}
User: Load wages.csv and regress salary on education and experience
      with robust standard errors.
\end{Sinput}

\noindent The language model interprets this request, selects the appropriate tool (\code{regression\_ols} with \code{robust="hc1"}), and returns both the numerical results and a natural language summary. For scripting and automation, the same methods are accessible through the CLI:

\begin{Sinput}
p2a data load wages.csv --name wages
p2a reg ols wages -y salary -x education experience --robust hc1
\end{Sinput}

\noindent Both pathways invoke the same \proglang{Rust} implementation and produce identical numerical results.

\subsection{How the principles work in practice}

\begin{figure}[htbp]
\centering
\includegraphics[width=\textwidth]{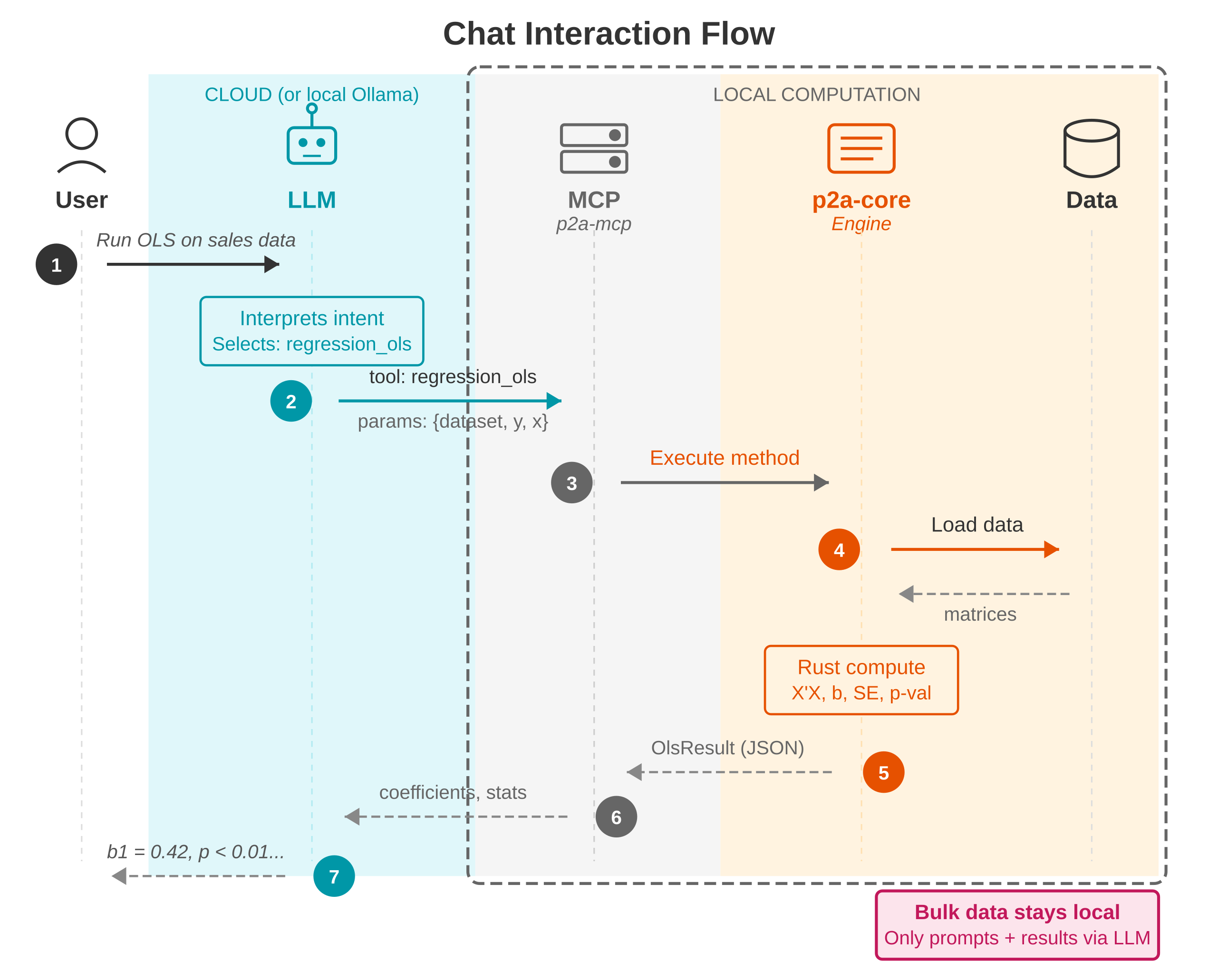}
\caption{Interaction flow from user request to result.
\textcircled{\raisebox{-0.5pt}{\scriptsize 1}}~The user describes
an analysis in natural language.
\textcircled{\raisebox{-0.5pt}{\scriptsize 2}}~The LLM interprets
the intent and emits a structured tool call with parameters.
\textcircled{\raisebox{-0.5pt}{\scriptsize 3}}~The MCP server
dispatches to the \proglang{Rust} engine.
\textcircled{\raisebox{-0.5pt}{\scriptsize 4}}~Data is loaded
locally into matrices.
\textcircled{\raisebox{-0.5pt}{\scriptsize 5}}~Results (JSON)
flow back through the MCP server.
\textcircled{\raisebox{-0.5pt}{\scriptsize 6}}--\textcircled{\raisebox{-0.5pt}{\scriptsize 7}}~The
LLM formats and explains the output to the user.
Bulk data (shaded region) never leaves the local machine.}
\label{fig:chat-flow}
\end{figure}

The communication flow (Figure~\ref{fig:chat-flow}) shows how Principle~1 (separation) operates concretely:

\begin{enumerate}
\item The user submits a natural language query.
\item The LLM interprets the request and generates a structured tool call with parameters (e.g., \code{regression\_ols} with \code{y\_var="salary"}, \code{robust="hc1"}, and the relevant column names).
\item The MCP server routes the call to the corresponding \proglang{Rust} method in \pkg{p2a-core}.
\item The core library performs computation locally.
\item Results (coefficients, standard errors, test statistics) are serialized to JSON and returned through the MCP server.
\item The LLM receives the results and formulates a natural language explanation.
\end{enumerate}

\noindent The LLM does not receive the dataset. It receives metadata at the time the dataset is ``loaded'' (including column names, types, row counts) and then sees the aggregated results after a computation has run. Data preview tools (\code{head}, \code{sample}) do transmit sample rows (default: 5 for \code{head}; the count is user-settable), and a few estimation tools return per-observation output (Supplementary Appendix~\ref*{app:privacy}); for complete data privacy, local LLM deployment via Ollama eliminates all external transmission.

Each tool returns its full result as serialized text: for regression this includes coefficients, standard errors, test statistics, $R^2$, $F$~statistic, and information criteria (AIC, BIC); for discrete choice, log-likelihood and pseudo-$R^2$; for time series, parameter estimates and residual diagnostics. The LLM then receives all of these and decides what to present based on the conversational context. This typically means highlighting coefficients and significance, and can also mean pointing to fit measures or diagnostics when the user asks follow-up questions or when values are unusual/extreme.

Each tool call triggers a fixed, validated \proglang{Rust} function (Section~\ref{sec:evaluation}). For linear regression, a \code{LinearEstimator} trait provides a consistent interface:

\begin{Code}
pub trait LinearEstimator {
    fn coefficients(&self) -> &Array1<f64>;
    fn std_errors(&self) -> &Array1<f64>;
    fn t_values(&self) -> Array1<f64>;    // default impl
    fn p_values(&self) -> Array1<f64>;    // default impl
    fn residuals(&self) -> Array1<f64>;
    fn n_obs(&self) -> usize;
    fn df(&self) -> usize;
}
\end{Code}

\noindent The implementors provide core results (coefficients, standard errors, residuals); derived statistics ($t$~values, $p$~values, confidence intervals) are computed by default implementations, enforced at compile time. The \code{LinearEstimator} trait currently covers OLS; other model families use their own result types: discrete choice models (\code{DiscreteResult}) return $z$-statistics, log-likelihood, and pseudo-$R^2$; panel models (\code{PanelResult}) include $R^2$ (within for FE, overall for RE) and group structure; time series models return information criteria and forecast output; clustering methods return cluster assignments, centroids, and inertia; and survival models use separate result types for Kaplan-Meier curves, Cox regression (with hazard ratios), and log-rank tests. All result types implement a common serialization interface so the MCP layer can return structured output regardless of the method family. Unlike, for example, \proglang{R}'s formula interface, the API uses explicit column names. These are the natural output of LLM parameter extraction, which identifies individual columns rather than constructing formula syntax. This design also simplifies the implementation: formula parsing, factor expansion, and interaction term handling are unnecessary when the caller specifies columns directly.

The \code{EconError} type provides structured error information (singular matrix, convergence failure, insufficient clusters) that enables the LLM to offer actionable recovery guidance.

Validation uses automated test suites that compare \proglang{Rust} output against reference \proglang{R} packages on shared datasets. Coefficients, standard errors, and test statistics are verified to relative tolerances that tighten with the sample size (for coefficients, from $10^{-6}$ below 100 observations to $10^{-10}$ above 1{,}000; for standard errors and test statistics, from $10^{-5}$ to $10^{-8}$); iterative estimators use a tolerance stated, with its reason, in each test.
 Intentional differences (e.g., using HC1 as the default robust standard error estimator rather than HC3, following \proglang{Stata}'s convention) are documented and tested separately. The validation approach is described further in Section~\ref{sec:evaluation}.

\subsection[Implemented methods (p2a-core)]{Implemented methods (\pkg{p2a-core})}

The \pkg{p2a-core} library contains 197 statistical/econometric methods, of which 143 are directly exposed as MCP tools.\footnote{We count as one \emph{method} each distinct statistical, econometric or machine-learning procedure that outputs an inferential or predictive result: a point estimator, a named hypothesis test, a decomposition, or a learning algorithm. We count a method only once even if many tools or CLI subcommands refer to it. Counts are at version 0.7.1 and unchanged since version 0.1.0.
 The remaining 54 methods are reachable from the \proglang{Rust} API but have no MCP tool.} Table~\ref{tab:method-categories} shows an overview of the method coverage (with standard abbreviations; see also Supplementary Appendix~\ref*{app:implementation} for more detailed documentation).

\begin{table}[htbp]
\centering
{\small
\begin{tabular}{lp{9.5cm}}
\toprule
Category & Methods \\
\midrule
Regression & OLS with HC0--HC3, clustered SEs, HAC, bootstrap, GLS, NLS, LOESS, splines, stepwise, quantile regression \\
Panel data & FE, RE, Hausman, HDFE~\citep{Gaure:2013}, panel GLS, Arellano-Bond GMM, panel unit root tests (LLC, IPS, Fisher) \\
IV & 2SLS, first-stage diagnostics, Sargan test, GMM \\
Causal (design) & DiD, staggered DiD~\citep{Callaway+SantAnna:2021}, Bacon decomposition~\citep{Goodman-Bacon:2021}, ETWFE~\citep{Wooldridge:2025}, sharp/fuzzy RD with CCT~\citep{Calonico+etal:2014}, multi-cutoff RD, synthetic control~\citep{Abadie+etal:2010}, gsynth~\citep{Xu:2017}, SCPI~\citep{Cattaneo+etal:2021} \\
Causal (treatment) & IPW, AIPW, matching, CBPS~\citep{Imai+Ratkovic:2014}, entropy balancing, GBM weighting, TMLE~\citep{vanderLaan+Rose:2011}, CTMLE, LTMLE, DML~\citep{Chernozhukov+etal:2018} \\
Discrete choice & Logit, probit, multinomial, conditional, mixed, ordered, negative binomial, ZIP/ZINB, hurdle \\
Time series & ARIMA, VAR, VARMA, VECM, IRF, Granger causality, STL/MSTL, Holt-Winters, structural TS, Kalman filter, GARCH, changepoint \\
Spatial & SAR, SEM, SAC, spatial probit, spatial panel, spatial GMM \\
Survival & Kaplan-Meier, log-rank, Cox PH, AFT, competing risks \\
Mediation & Causal mediation, natural effects, sensitivity~\citep{Cinelli+Hazlett:2020}, E-values, Balke-Pearl bounds \\
Statistical tests & 50+ tests: $t$-tests, ANOVA, MANOVA, $\chi^2$, Fisher, Wilcoxon, Kruskal-Wallis, Friedman, Shapiro-Wilk, KS, Tukey HSD \\
\bottomrule
\end{tabular}}
\caption{Implemented method categories. Supplementary
Appendix~\ref*{app:implementation} provides full documentation;
Table~\ref{tab:method-coverage} lists unimplemented categories with
recommended alternatives.}
\label{tab:method-categories}
\end{table}

\subsection[The MCP tool layer (p2a-mcp)]{The MCP tool layer (\pkg{p2a-mcp})}

The \pkg{p2a-mcp} server exposes tools organized into categories that mirror the core library (Table~\ref{tab:mcp-tools}).

\begin{table}[htbp]
\centering
{\small
\begin{tabular}{llr}
\toprule
Category & Examples & Tools \\
\midrule
\multicolumn{3}{l}{\emph{Analysis methods}} \\
Regression & \code{regression\_ols}, \code{regression\_quantreg} & 22 \\
Panel data & \code{panel\_fixed\_effects}, \code{hausman\_test} & 9 \\
Discrete choice & \code{logit}, \code{probit} & 10 \\
Causal inference & \code{iv\_2sls}, \code{diff\_in\_diff}, \code{treatment\_tmle} & 36 \\
Time series & \code{ts\_arima\_fit}, \code{ts\_var} & 32 \\
Spatial econometrics & \code{sar\_model}, \code{moran\_test} & 10 \\
Survival analysis & \code{kaplan\_meier}, \code{cox\_ph} & 5 \\
Hypothesis tests & \code{hypothesis\_t\_test}, \code{hypothesis\_ks\_test} & 20 \\
Statistics & \code{anova\_one\_way}, \code{multivariate\_factanal} & 26 \\
Machine learning & \code{ml\_kmeans}, \code{ml\_pca} & 18 \\
\emph{Subtotal} & & \emph{188} \\
\midrule
\multicolumn{3}{l}{\emph{Supporting tools}} \\
Data management & \code{load\_dataset}, \code{describe\_dataset} & 7 \\
Data transformation & \code{munge\_filter}, \code{munge\_join} & 35 \\
Data cleaning & \code{data\_quality\_profile}, \code{verify\_cleaning} & 10 \\
Visualization & \code{viz\_scatter}, \code{viz\_histogram} & 13 \\
Database access & \code{db\_sqlite\_query}, \code{db\_duckdb\_query} & 7 \\
Session utilities & \code{set\_seed}, \code{server\_stats} & 7 \\
Tool search & \code{search\_tools}, \code{tool\_info} & 3 \\
\emph{Subtotal} & & \emph{82} \\
\midrule
\textbf{Total} & & \textbf{270} \\
\bottomrule
\end{tabular}}
\caption{MCP tool categories. Tool count per handler category at version
0.7.1 (unchanged since 0.1.0). Each tool is described by a JSON Schema that LLMs use for parameter
extraction. The 188 analysis tools expose 143 distinct methods as defined
in the text: several tools can serve one method, for instance
\code{ts\_arima\_fit} and \code{ts\_arima\_forecast}, or
\code{regression\_ols} and its alternative variance estimators. The 82
supporting tools implement no statistical method and carry none of the
paper's validation claims.}
\label{tab:mcp-tools}
\end{table}

Each tool has a JSON Schema defining required and optional parameters. Schema design minimizes required parameters to reduce LLM errors and provides sensible defaults (e.g., HC1 for robust standard errors). Tool descriptions are written to be interpretable by LLMs, specifying when each tool is appropriate. For example:

\begin{Code}
{
  "name": "regression_ols",
  "description": "Run OLS regression with optional robust SEs",
  "inputSchema": {
    "required": ["dataset", "y_var", "x_vars"],
    "properties": {
      "dataset": {"type": "string"},
      "y_var": {"type": "string"},
      "x_vars": {"type": "array", "items": {"type": "string"}},
      "robust": {"type": "string", "enum": ["hc0","hc1","hc2","hc3"]},
      "cluster_var": {"type": "string"}
    }
  }
}
\end{Code}

\noindent Note the distinction between MCP tools and core methods: tools serve as entry points that may invoke multiple methods. The \code{regression\_ols} tool provides access to OLS with several covariance estimators (HC0--HC3, clustered, HAC), each a distinct method in \pkg{p2a-core}. This mapping approach makes it easier to manage the LLM's selection task and at the same time allows for access to the full library.

After consolidation, the full MCP server exposes 270~tools whose definitions (names, descriptions and JSON schemas) consume about 120{,}000 tokens by the server's own estimate of four characters per token, which is a substantial share of current context windows.  Since sending all schemas with every request would leave little room for conversation history, the built-in chat interface filters to 119~Tier-1 tools (about 53{,}000 tokens), covering the most common analytical workflows.
  The evaluation in Section~\ref{sec:evaluation} uses this same 119-tool set. External MCP clients receive the complete schema and can apply their own filtering.

The static Tier-1 set does not, however, have to cap the methods reachable in a conversation. The server also exposes meta-tools (\code{search\_tools}, \code{list\_tool\_categories} and \code{tool\_info}) that let a model retrieve schemas for the remaining methods on demand. They are offered to external MCP clients; the built-in chat interface does not include them in the tool list it sends to its model.
 With them, rather than loading every schema upfront, the model issues a natural-language query (e.g., ``test for serial correlation in panel data'') and receives only the matching tools. Per-request schema cost is thus bounded by the client's base tool set plus any retrieved matches and does not grow with the size of the library, decoupling token usage from method count. The current implementation scores this search lexically, with a domain-specific synonym map; embedding-based retrieval is a natural refinement. We evaluate tool selection over the Tier-1 set (Section~\ref{sec:evaluation}); the on-demand discovery path is implemented but not separately benchmarked.

\paragraph{Multi-turn context management.}
Chat-first analysis is inherently iterative: rather than asking a single question, users refine specifications and build on earlier output across many turns.  Supporting this requires carrying the conversation forward; that is, the system includes prior tool calls and their results in the history sent to the LLM.  However, there is a limit to how much of such history can fit into the context window. Therefore, the number of turns in the chat-interaction a model can sustain is limited and must thus be managed explicitly.  Each assistant message that triggered a tool call is stored with the corresponding \code{tool\_calls} field, and followed by a \code{tool} role message with the result (truncated to 2{,}000 characters to prevent context overflow). This enables the LLM to easily recognize references like ``those results'' or ``now try with clustered standard errors'' by inspecting what was previously computed.  A token budget tracker estimates context usage across the system prompt, conversation history, tool schemas, and the current query. When the budget gets closer to the model's context window, older turns are summarized (retaining tool names and key results) while recent turns are kept verbatim.  Based on our end-to-end testing of this setup, a 128K-context model supports about 25 to 35 substantive turns before summarization begins. Note, though, that depending on the specific use case, it could also be lower numbers.

\paragraph{Diagnostic warnings.}
Beyond executing methods, the system generates data-driven warnings when results suggest potential violations of identifying assumptions. Warnings are non-blocking (i.e., results are always returned) but they highlight conditions that warrant careful interpretation.

For instrumental variables, the first-stage $F$-statistic of the excluded instruments (the partial $F$, or its heteroskedasticity-robust Wald form) is checked against the conventional rule-of-thumb threshold of 10~\citep{Staiger+Stock:1997}. For staggered difference-in-differences, a joint Wald test of the pre-treatment effects is computed automatically.
 For matching, balance diagnostics flag standardized mean differences exceeding 0.1~\citep{Austin:2011}. For regression discontinuity, effective sample sizes within the bandwidth are checked against minimum thresholds.

Warnings are provided in a structured way with messages including a severity level, a diagnostic message, the assumption at risk, and suggested  steps for improving. The thresholds are deliberately conservative (e.g., $F < 10$ for weak instruments, SMD $> 0.1$ for balance), which may produce false positives in settings where these rules of thumb are known to be overly strict. That is, we prefer occasional unnecessary warnings to missed violations, as users can still evaluate the diagnostic evidence and disregard warnings they judge inapplicable.        

\subsection{Implementation choices}

As one single core library provides all the methods which then are exposed through one standardized interface, and because users invoke those methods in natural language rather than in the syntax of a particular statistical language, we are essentially free in choosing the implementation language for \pkg{p2a}: nothing requires it to be a language researchers already use. We can therefore choose the language purely on engineering grounds: on the one hand, we want the validated methods to remain correct across deployments, and, on the other hand, the analytics computations to run very efficiently/fast on the user's own machine. \proglang{Rust} satisfies both of these requirements. 

Implementing statistical methods in a systems language also costs far less now compared to a few years ago.  Agentic coding tools and highly capable LLMs for code generation make it feasible to produce high-quality, validated implementations of textbook algorithms at low marginal cost, and this cost continues to decline.\footnote{Nearly all \proglang{Rust} code in \pkg{prompt2analytics} was written with the assistance of Claude Code (Anthropic's agentic coding tool), including the core statistical implementations, MCP server, and test suites. Our (human) review focused therefore much more on algorithmic correctness, API design, and validation against reference implementations and simulations.}

The ecosystem provides the necessary components: \pkg{polars} for data manipulation~\citep{polars}, \pkg{ndarray} for array operations~\citep{ndarray}, \pkg{faer} for linear algebra~\citep{faer}, and \pkg{rayon} for data parallelism~\citep{rayon} (used to parallelize compute-intensive estimators across CPU cores; the benchmarks of Section~\ref{sec:deployment} restrict it to one thread, as \proglang{R} runs single-threaded). All computations use 64-bit floating-point arithmetic throughout, matching \proglang{R}'s precision. To our knowledge, no econometrics or data analytics library has previously been available for \proglang{Rust}; \pkg{p2a-core} addresses this gap.\footnote{\pkg{p2a-core} and the other crates are available at \url{https://github.com/umatter/prompt2analytics}.}

Several additional design choices merit brief explanation. For conversation persistence, the web application uses SurrealDB, an embedded document database for storing conversation history. Its embedded operation requires no external service; its flexible schema accommodates evolving conversation structures without migrations. Analytical datasets are held in memory during sessions and not persisted, limiting storage to lightweight metadata.

Regarding security, tools have fixed descriptions embedded in the server binary; external modification requires rebuilding. No arbitrary code execution is possible. Tool calls are logged and can be inspected. Dataset access requires explicit loading; the server has no ambient filesystem access. Nevertheless, users should avoid loading untrusted data files that could contain injection payloads, and prefer local LLM deployment for high-security environments.


\section{Examples} \label{sec:examples}

In this section, we show how \pkg{prompt2analytics} can be used through its natural language chat interface. We use the Grunfeld investment data~\citep{Baltagi:2013}, a classic panel dataset with 200 observations (10 firms over 20 years) containing firm investment, market value, and capital stock. The dataset is included in the \pkg{plm} package; we provide it as \code{grunfeld.csv} in the supplementary materials.

We first show examples where the system works as intended by focusing on individual short steps. Then, we also present examples (Section~\ref{sec:examples-realistic}) that demonstrate a realistic multi-step workflow, including proactive method selection, clustered inference, and multicollinearity detection. Supplementary Appendix~\ref*{app:extended-examples} provides additional examples including data cleaning workflows and a comparison with equivalent \proglang{R} code.

\subsection{Chat interface} \label{sec:examples-chat}

The \code{p2a chat} command starts \pkg{p2a} in the terminal and connects to a running \pkg{p2a-mcp} HTTP server and streams responses via server-sent events. This means that all LLM calls, tool execution, and session management happen on the server side.  We can describe our analysis goals in plain language, and the LLM translates these into structured tool calls executed by the MCP server. These tool invocations are also shown in the terminal (tool name, arguments, elapsed time), followed by the LLM's plain text response/interpretation. For the examples below, we have used Claude Sonnet~4.6 as the LLM that interprets the prompts and selects the tool calls.\footnote{Other models (GPT-4.1~Mini, Ministral~3B, etc.)\ produce similar results with slight differences in explanation style. The outputs shown here are lightly condensed for space.} 

A typical session begins by loading data and examining its structure:

\begin{Sinput}
p2a> Load the Grunfeld investment dataset from grunfeld.csv and show me
     what's in it.
\end{Sinput}

\begin{Soutput}
  [tool] load_dataset (name="grunfeld", path="grunfeld.csv")  done 6ms
  [tool] head_dataset (dataset="grunfeld", n=10)              done 1ms
  [tool] describe_dataset (dataset="grunfeld")                done 0ms

Dataset Overview: 200 rows, 5 columns, no missing values.

| Column  | Type    | Description                                  |
|---------|---------|----------------------------------------------|
| firm    | Integer | Firm identifier (1-10, 10 firms)             |
| year    | Integer | Year (1935-1954)                             |
| inv     | Float   | Gross investment (dependent variable, M$)    |
| value   | Float   | Market value of the firm (M$)                |
| capital | Float   | Capital stock (net plant & equipment, M$)    |

Classic panel dataset: 10 firms x 20 years = 200 balanced observations.
\end{Soutput}

The next example shows cross-sectional regression with heteroskedasticity-consistent standard errors.\footnote{HC1 is the default robust standard error estimator when robust SEs are requested. HC1 applies a degrees-of-freedom correction $n/(n-k)$ to HC0, improving small-sample performance.}

\begin{Sinput}
p2a> Run a regression of investment on market value and capital stock.
     Use robust standard errors.
\end{Sinput}

\begin{Soutput}
  [tool] regression_ols (dataset="grunfeld", y="inv",
           x=["value","capital"])                              done 5ms

OLS Regression Results (HC1 robust standard errors)
Dependent variable: inv

| Variable    |    Coef |  Std Err |      t | P>|t| |
|-------------|--------:|---------:|-------:|------:|
| (Intercept) | -42.714 |   11.575 | -3.690 | 0.000 |
| value       |   0.116 |    0.007 | 16.967 | 0.000 |
| capital     |   0.231 |    0.049 |  4.721 | 0.000 |

R-squared: 0.812,  Adj. R-squared: 0.811
F-statistic: 426.58 (p < 0.001),  Observations: 200

Both market value and capital stock are highly significant predictors of
investment.  A $1M increase in market value is associated with $0.116M
more in gross investment, holding capital constant.
This is pooled OLS---it ignores the panel structure (firm fixed effects).
\end{Soutput}

\noindent The $F$~statistic in this output is the classical one, computed from the residual sums of squares and so unaffected by the choice of standard errors.\footnote{Since version 0.7.0, a regression with robust or clustered standard errors also reports the overall Wald $F$ computed with that covariance, as \pkg{lmtest}'s \fct{waldtest} with \code{vcov = vcovHC(m, type = "HC1")} does; here it is 178.83 on 2 and 197 degrees of freedom, and the classical $F$ is labeled as such.}

For panel data, users can request fixed effects estimation in natural language:

\begin{Sinput}
p2a> The data has a panel structure. Run a fixed effects regression
     controlling for firm-specific effects.
\end{Sinput}

\begin{Soutput}
  [tool] panel_fixed_effects (dataset="grunfeld", y="inv",
           x=["value","capital"], entity_var="firm")           done 2ms

Fixed Effects (Within) Estimation
Dependent variable: inv,  Entity fixed effects: firm (10 levels)

| Variable |    Coef |  Std Err |      t | P>|t| |
|----------|--------:|---------:|-------:|------:|
| value    |   0.110 |    0.012 |  9.288 | 0.000 |
| capital  |   0.310 |    0.017 | 17.867 | 0.000 |

R-squared (within): 0.767,  Observations: 200,  Groups: 10
F-statistic: 309.01 (p < 0.001)

The capital stock coefficient increases from 0.231 to 0.310 after
controlling for firm fixed effects---pooled OLS was underestimating the
within-firm effect.  Market value is slightly lower (0.116 -> 0.110),
suggesting some of the pooled effect was driven by cross-firm differences.
\end{Soutput}

Users can request specification tests without knowing the technical details:

\begin{Sinput}
p2a> Should I use fixed effects or random effects for this analysis?
\end{Sinput}

\begin{Soutput}
  [tool] hausman_test (dataset="grunfeld", y="inv",
           x=["value","capital"], entity_var="firm")           done 60ms

Hausman Test Results
H0: Random effects is consistent and efficient
H1: Fixed effects is consistent; random effects is inconsistent

Chi-squared statistic: 0.618
Degrees of freedom: 2
P-value: 0.734

Coefficient comparison:
| Variable | Fixed Effects | Random Effects | Difference |
|----------|-------------:|---------------:|-----------:|
| value    |        0.110 |          0.110 |      0.000 |
| capital  |        0.310 |          0.308 |      0.002 |

With p = 0.734, we fail to reject H0---random effects appears
consistent. However, the Hausman test has limited power with only
10 entities. Economically, unobserved firm characteristics likely
correlate with market value and capital, arguing for fixed effects.
Since FE and RE estimates are nearly identical here, the practical
choice matters less for this dataset.
\end{Soutput}

In this example, the test statistics ($\chi^2$, $p$~value, degrees of freedom) come from the \proglang{Rust} backend;\footnote{This session was recorded with version 0.1.0. Version 0.7.1 computes the test from the full fixed- and random-effects covariance matrices, as \fct{phtest} in \pkg{plm} does, and reports $\chi^2 = 2.330$ ($p = 0.312$) on these data; the conclusion is the same.} the interpretive caveat about limited power with few entities is generated by the LLM. Note how the LLM adds contextual interpretation, including caveats about assumptions and limitations that depend on the specific results observed.  As discussed in Section~\ref{sec:defining}, it is still the responsibility of the user to ultimately judge whether these interpretations are warranted.

Of course, we may also want to account for time-specific shocks that affect all firms at once (e.g., macroeconomic conditions that vary from year to year) in addition to the firm-level heterogeneity already absorbed.  The user simply asks for both dimensions, and the system fits a multi-way (here, two-way) fixed-effects model:

\begin{Sinput}
p2a> Control for both firm and year fixed effects in the regression.
\end{Sinput}

\begin{Soutput}
  [tool] panel_hdfe (dataset="grunfeld", y="inv",
           x=["value","capital"], fe=["firm","year"])          done 5ms

High-Dimensional Fixed Effects Estimation
Dependent variable: inv
Fixed effects: firm (10 levels), year (20 levels)

| Variable |    Coef |  Std Err |      t | P>|t| |
|----------|--------:|---------:|-------:|------:|
| value    |   0.118 |    0.019 |  6.137 | 0.000 |
| capital  |   0.358 |    0.054 |  6.579 | 0.000 |

R-squared (within): 0.720,  Observations: 200
F-statistic: 217.44 (p < 0.001),  Convergence: 2 iterations

Adding year fixed effects absorbs common macro shocks (recessions, WWII,
post-war boom), revealing a stronger capital-investment relationship
(0.358, up from 0.310 in the firm-FE-only model).
\end{Soutput}

Users can also request diagnostic tests in natural language:

\begin{Sinput}
p2a> Check the regression assumptions for the OLS model.
\end{Sinput}

\begin{Soutput}
  [tool] regression_diagnostics (dataset="grunfeld", y="inv",
           x=["value","capital"])                              done 22ms

Jarque-Bera Test (Normality of residuals)
Statistic: 89.57,  P-value: 0.000
Conclusion: Residuals deviate significantly from normality.

Breusch-Pagan Test (Heteroskedasticity)
LM statistic: 55.25,  P-value: 0.000
Conclusion: Evidence of heteroskedasticity; robust SEs recommended.

Durbin-Watson Statistic (Autocorrelation)
Statistic: 0.358
Interpretation: Strong positive serial autocorrelation (expected in
panel data where investment decisions persist over time).

Variance Inflation Factors
value: 1.31,  capital: 1.31
No multicollinearity detected (VIF < 5).
The high condition number (2,458) is driven by variable scale, not
true collinearity.
\end{Soutput}


\noindent All analyses are also accessible through a command-line interface; see Supplementary Appendix~\ref*{app:cli-examples}. The CLI supports JSON output (\code{-F json}) for integration with scripting pipelines:

\begin{Sinput}
$ p2a -F json reg ols grunfeld -y inv -x value capital --robust hc1
\end{Sinput}

\begin{Soutput}
{
  "method": "OLS Regression",
  "r_squared": 0.8124,
  "adj_r_squared": 0.8105,
  "r_squared_type": "ordinary",
  "se_type": "HC1",
  "statistic": "t",
  "n_observations": 200,
  "coefficients": [
    {"name": "(Intercept)", "coefficient": -42.714,
     "std_error": 11.575, "t_value": -3.690, "p_value": 0.0003},
    {"name": "value", "coefficient": 0.1156,
     "std_error": 0.0068, "t_value": 16.967, "p_value": 2.2e-40},
    {"name": "capital", "coefficient": 0.2307,
     "std_error": 0.0489, "t_value": 4.721, "p_value": 4.5e-06}
  ]
}
\end{Soutput}

\noindent This enables piping results to \code{jq} for extraction or to \proglang{Python}/\proglang{R} scripts for further processing.

\subsection{Realistic use and error handling} \label{sec:examples-realistic}

In the preceding examples we have deliberately used the Grunfeld investment data (a textbook panel dataset that is often used in econometrics courses and shipped with standard statistical software). However, in practice we hardly ever work with such tidy and well known datasets. To demonstrate how the system works under more realistic conditions, we now construct a synthetic employee training dataset. Thereby, we also intentionally inject problems into the synthetic dataset, most notably a pair of perfectly correlated covariates. In order to make it even harder for the LLM, we drive the session with high-level, loosely formulated instructions rather than precise method requests. This lets us validate and demonstrate how the system behaves under realistic friction: does it select an appropriate method from a vague description, apply sensible defaults such as clustered standard errors, and point to diagnostic issues instead of just returning a misleading result?\footnote{The dataset contains 1,200 observations (200 employees $\times$ 6 periods) with treatment/control groups, and perfectly correlated covariates (for multicollinearity). The transcript was recorded via \code{p2a chat --script prompts.txt --record transcript.txt}.}

Note how the LLM correctly selects difference-in-differences and proactively clusters standard errors at the employee level:

\begin{Sinput}
p2a> Analyze whether the training program affected employee performance.
     The data has employees observed before and after training, with a
     control group that didn't receive training.
\end{Sinput}

\begin{Soutput}
  [tool] diff_in_diff (dataset="training", dep_var="performance",
           post_var="post_training", treatment_var="training_group",
           cluster_var="employee_id")                                done 6ms
  [tool] panel_fixed_effects (dataset="training",
           entity_var="employee_id", y="performance",
           x=["post_training","training_group"])                     done 5ms

Difference-in-Differences Estimation (clustered by employee_id)

| Group      | Pre-Training | Post-Training | Change |
|------------|-------------:|--------------:|-------:|
| Control    |        3.002 |         3.127 | +0.125 |
| Treated    |        3.424 |         3.763 | +0.339 |
| DiD Effect |              |               | +0.213 |

The ATT estimate is +0.213 (SE: 0.035, t = 6.06, p < 0.001),
with standard errors clustered across 200 employees. The training
program improved performance by approximately 0.21 points---roughly
a 6\% lift relative to the treated group's pre-training mean.
\end{Soutput}

\noindent The LLM passed \code{cluster\_var="employee\_id"} without being asked---it recognized that panel DiD requires clustered inference. The user can verify this by requesting explicit clustering:

\begin{Sinput}
p2a> Run the difference-in-differences again but with standard errors
     clustered at the employee level.
\end{Sinput}

\begin{Soutput}
  [tool] diff_in_diff (dataset="training", dep_var="performance",
           post_var="post_training", treatment_var="training_group",
           cluster_var="employee_id")                                done 9ms

| Variable              |    Coef | Cluster SE |      t | P>|t| |
|-----------------------|--------:|-----------:|-------:|------:|
| training_group        |   0.422 |      0.072 |  5.87  | 0.000 |
| post_training         |   0.125 |      0.023 |  5.37  | 0.000 |
| DiD (ATT)             |   0.213 |      0.035 |  6.06  | 0.000 |

The ATT remains +0.213 with clustered SE of 0.035 (p < 0.001).
\end{Soutput}

When perfectly correlated covariates are added, the system detects multicollinearity and explains both the symptoms and the fix:

\begin{Sinput}
p2a> Add years_since_hire to the model alongside tenure.
\end{Sinput}

\begin{Soutput}
  [tool] regression_clustered (cluster1="employee_id",
           dataset="training", y="performance",
           x=["training_group","post_training","did",
               "tenure","years_since_hire"])                         done 14ms

Multicollinearity Warning: tenure and years_since_hire are
near-perfectly collinear

| Variable         | Estimate | Std. Error |
|------------------|---------:|-----------:|
| tenure           |    0.438 |        --- |
| years_since_hire |   -0.438 |        --- |
| DiD (ATT)        |    0.213 |      0.035 |

The two variables are essentially measuring the same quantity
(years_since_hire = tenure + constant). Standard errors cannot be
computed individually. The DiD estimate remains stable at +0.213
(p < 0.001)---the treatment effect is unaffected.

Recommendation: include only one of the two variables.
\end{Soutput}

\noindent The system diagnoses the problem from the numerical symptoms rather than simply reporting a matrix singularity error. The LLM's explanation distinguishes between the unreliable individual coefficients and the stable treatment effect---a nuance that requires understanding both the computation and the research design.

The session continues with a logit model for bonus receipt with department fixed effects---a discrete choice model with high-dimensional FE estimated via IRLS:

\begin{Sinput}
p2a> Fit a logit model for bonus with department fixed effects.
\end{Sinput}

\begin{Soutput}
  [tool] feglm (dataset="training", family="logit",
           fe=["department"],
           x=["performance","tenure","training_group",
               "post_training"])                                     done 102ms

Logit Model for Bonus (Department FE, 5 levels absorbed)
Observations: 1,200 (436 bonuses),  Pseudo R-squared: 0.082

| Variable       |    Coef | Std Err |      z | P>|z| |
|----------------|--------:|--------:|-------:|------:|
| performance    |   0.305 |   0.105 |  2.90  | 0.004 |
| tenure         |   0.000 |   0.011 |  0.03  | 0.977 |
| training_group |  -0.004 |   0.138 | -0.03  | 0.978 |
| post_training  |   0.118 |   0.128 |  0.92  | 0.359 |

Performance is the only significant predictor of bonus receipt.
The training program does not independently affect bonuses beyond
its indirect effect through improved performance.
\end{Soutput}

\noindent Taken together, this session has demonstrated the system across three method categories: difference-in-differences, regression with clustered standard errors and diagnostic checks, and FEGLM (discrete choice with high-dimensional fixed effects).

\subsection{Beyond regression: time series} \label{sec:examples-ts}


Finally, let us briefly demonstrate the model in a different methods context: a time series workflow based on a synthetic dataset containing a quarterly time series reflecting GDP growth (280 observations, labeled as quarters from 1954 to 2023).\footnote{The prompts, tool calls and conclusions are those of a session recorded with version 0.1.0; the tool results shown are those of version 0.7.1, obtained by replaying the same tool calls against the \pkg{p2a-mcp} server (script and output in the replication materials). Version 0.7.1 fits ARIMA by conditional sum of squares, as \code{arima(method = "CSS")}, and reports the series mean as the intercept; the equation below shows the constant implied by it.} In this methodological context, we want to demonstrate what a transition between specific methods within a single conversation can look like: from stationarity testing to univariate modeling, and then a request for residual diagnostics.

\begin{Sinput}
p2a> Load gdp_quarterly.csv as gdp and check whether GDP growth
     is stationary.
\end{Sinput}

\begin{Soutput}
  [tool] load_dataset (name="gdp",
           path="validation/datasets/gdp_quarterly.csv")            done
  [tool] timeseries_pp_test (column="gdp_growth", dataset="gdp")    done

Phillips-Perron Test (gdp_growth)
Z(tau) statistic: -12.02,  Truncation lag: 5,  P-value: <= 0.01
GDP growth is stationary. No differencing needed.
\end{Soutput}

\begin{Sinput}
p2a> Fit an ARIMA model to GDP growth. Let the system pick the order.
\end{Sinput}

\begin{Soutput}
  [tool] ts_arima_fit (column="gdp_growth", d=0, dataset="gdp",
           p=1, q=1)                                                done

ARIMA(1,0,1): gdp_growth_t = 0.233 + 0.549 * gdp_growth_{t-1}
              + e_t - 0.249 * e_{t-1}      (series mean 0.517)
AIC: 660.93,  Observations: 280
\end{Soutput}

\begin{Sinput}
p2a> Check for residual autocorrelation in the ARIMA model.
\end{Sinput}

\begin{Soutput}
  [tool] regression_bgtest (dataset="gdp", order=4,
           x=["year","quarter"], y="gdp_growth")                    done
  [tool] timeseries_acf (acf_type="partial", column="gdp_growth",
           dataset="gdp", lag_max=12)                               done
  [tool] ts_arima_fit (column="gdp_growth", d=0, dataset="gdp",
           p=2, q=2)                                                done

Breusch-Godfrey Test (up to lag 4)
LM statistic: 32.12,  p-value: < 0.0001
Residual autocorrelation detected.

Remediation: ARIMA(2,0,2) was fitted but does not improve AIC
(664.6 vs 660.9). The remaining autocorrelation is statistically
significant but economically modest (auxiliary $R^2 = 0.115$).
Recommendation: retain ARIMA(1,0,1) and apply HAC standard errors
for downstream inference.
\end{Soutput}

\noindent The third step contains an error of the kind a user has to catch. Asked to check the ARIMA model for residual autocorrelation, the model called \code{regression\_bgtest} with \code{gdp\_growth} as the response and \code{year} and \code{quarter} as regressors, so the Breusch-Godfrey test was run on the residuals of that regression, not on the residuals of the ARIMA(1,0,1) model. The conclusion it drew (autocorrelation left in the ARIMA residuals, and the remediation built on it) is therefore not supported by this test. The slip is visible because the tool call and its arguments are shown; checking them is the verification of tool selection and parameters that Section~\ref{sec:defining} asks of users.

\noindent Note how order selection is delegated to the LLM, which chooses $p$, $d$, $q$ based on the stationarity test result (and its training knowledge). \proglang{R}'s \code{auto.arima()}, for example, would perform a systematic stepwise search over candidate orders~\citep{Hyndman+Khandakar:2008}.

These examples illustrate what the system can do; the next section measures how reliably it does so. We evaluate tool selection accuracy across six models and numerical correctness of the underlying \proglang{Rust} implementations.


\section{How well does it work?} \label{sec:evaluation}

This section evaluates how well the LLM selects the right tool with the right parameters.  The numerical correctness of the underlying \proglang{Rust} implementations is a separate question, validated in detail in Supplementary Appendix~\ref*{app:numerical-validation}; we summarize the headline results here.  A total of 475 methods and interface entries (some of them command-line and MCP surfaces of a method) are pinned to an established \proglang{R} reference implementation (among them \fct{lm}/\pkg{sandwich}, \pkg{plm}/\pkg{fixest}, \fct{glm}, \pkg{MASS}, \pkg{pscl}, \pkg{survival}, \pkg{AER}, \pkg{rdrobust}, \pkg{forecast}, and \proglang{R}'s \pkg{stats}): their tests compare every reported number with a committed \proglang{R} reference case under sample-size-dependent tolerances; where a quantity still differs from \proglang{R} (in 82 of the 475), the difference is recorded as a known deviation.
  OLS coefficients match \proglang{R}'s \fct{lm} to about 14 significant digits even on the near-singular Longley design (condition number $> 10^9$); robust standard errors match \pkg{sandwich} to $< 10^{-7}$, panel fixed effects match \pkg{plm} to $< 10^{-6}$, and two-way high-dimensional fixed effects match \pkg{fixest} to $< 10^{-6}$.  In total, 1{,}632~validation tests span all method categories; 1{,}458 of them compare against one of 405~\proglang{R} reference cases, and the others check mathematical properties or recover known parameters from simulated data.
 They are complemented by a Monte Carlo framework that confirms correct confidence-interval coverage, standard-error calibration, Type~I error rates, and power.  Numerical correctness is therefore not the bottleneck, so the remainder of this section focuses on the harder, stochastic question of whether the LLM routes each request to the right tool with the right parameters.


\subsection{Tool selection evaluation}

Although it sounds like the simplest possible test, this single-turn evaluation is in fact harder than a real deployment evaluation: the LLM sees one instruction with no conversation history and has no chance to ask a clarifying question (nor does it get a second attempt after a misstep). Thus, each LLM reaction to a prompt is scored in isolation. In addition, one third of the prompts are deliberately \emph{vague}, the kind of under-specified request a user would normally refine interactively. We therefore read the results from this evaluation exercise as a conservative lower bound on how reliable tool selection is.

Specifically, we use 32~test cases, each with three prompt clarity levels (i.e., either precise, moderate, or vague) to evaluate LLM tool selection (in a single turn interaction). In total, the 96 test cases include regression, panel data, causal inference, discrete choice, time series, hypothesis testing, machine learning, and data munging. The outcome (tool selection) is classified as \emph{adequate} if it achieves $\geq 62.5\%$ of the applicable maximum (5/8 for numeric tasks, 4/6 when numerical correctness is N/A). All evaluations used temperature~$= 0$ for deterministic output.\footnote{We provide the details on the evaluation procedure, including the evaluation harness, all 96~prompts (\code{test\_cases.json}), dataset generators, and scoring data in the supplementary materials.}

\noindent Table~\ref{tab:model-results} lists the six LLMs evaluated together with their single-turn adequate rates. All models were accessed through OpenRouter in November~2026 (the Claude models through its OpenAI-compatible interface). Note that API-served models may change over time and exact replication of cloud-hosted results may thus not be possible. This single-turn evaluation was run with \pkg{prompt2analytics}~0.7.2, a maintenance release that differs from version 0.7.1, the version described in the rest of the paper, in its chat system prompt (see the discussion of Llama~4~Scout below) and in bug fixes outside the tools' interface; the multi-turn evaluation below was run with the same version. Both expose the same 270 tools and the same 119-tool Tier-1 set as version 0.1.0, the version of the earlier evaluation runs, but many tool descriptions have been revised since then, some tools gained optional parameters, and a few defaults changed (for instance, ARIMA no longer adds a drift term unless asked). The tool loop of the later versions also differs:
 it refuses calls to internal and unregistered tools, cuts each tool result to 16~KiB before it re-enters the model, and passes the loaded datasets' description to the model as a delimited data block.

\begin{table}[htbp]
\centering
{\small
\begin{tabular}{lllr}
\toprule
Model & Version ID & Parameters & Adequate (\%) \\
\midrule
Haiku 4.5 & \code{anthropic/claude-haiku-4.5} & --- & 93.8 \\
GPT-4.1 Mini & \code{openai/gpt-4.1-mini} & --- & 89.6 \\
Sonnet 4.6 & \code{anthropic/claude-sonnet-4.6} & --- & 86.5 \\
Ministral 3B & \code{mistralai/ministral-3b-2512} & 3B & 84.4 \\
Gemini 2.5 Flash & \code{google/gemini-2.5-flash} & --- & 71.9 \\
Llama 4 Scout & \code{meta-llama/llama-4-scout} & 109B (17B active) & 56.2 \\
\bottomrule
\end{tabular}}
\caption{Models evaluated and single-turn adequate rates. 96~single-turn
prompts (32~test cases $\times$ 3~clarity levels), temperature~$= 0$.
Accessed November~2026 through OpenRouter (\pkg{prompt2analytics}~0.7.2). Cloud-served model weights may be updated without
notice; for reproducible local deployment, pin Ollama models by digest.
Parameter counts marked ``---'' are not publicly disclosed.}
\label{tab:model-results}
\end{table}

The results demonstrate that tool selection is achievable even by smaller models.  Claude Haiku~4.5 achieves the highest adequate rate (93.8\%), followed closely by GPT-4.1~Mini (89.6\%) and Claude Sonnet~4.6 (86.5\%).  Importantly, the small Ministral~3B (small enough to run on a modern laptop with only 6~GB VRAM) achieves 84.4\% on a single attempt (only 2~percentage points below Sonnet~4.6).
 This means that this model, as the LLM in \pkg{p2a}, would be viable for local and thus fully private usage of chat-first data analytics.

\begin{figure}[htbp]
\centering
\includegraphics[width=0.95\textwidth]{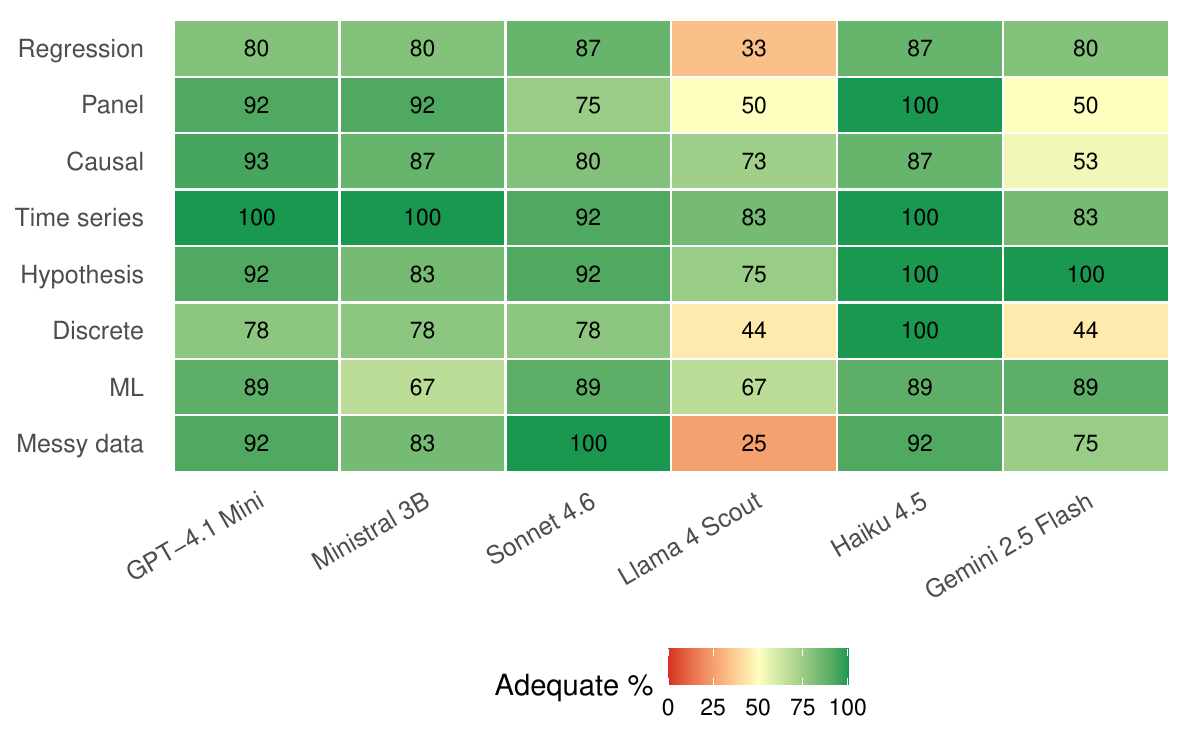}
\caption{Adequate rate by test category and model (red = low,
green = high).  The adequate rate is the fraction of prompts that score
at least 62.5\% of the possible maximum across the four 0--2 scoring
dimensions (tool selection, parameter extraction, numerical correctness,
and interpretation quality).}
\label{fig:accuracy-category}
\end{figure}

Figure~\ref{fig:accuracy-category} shows adequate rates by category. Performance is generally high for time series (83--100\%) and hypothesis testing (75--100\%), and the errors tend to be concentrated in edge cases requiring fine distinctions between related methods. Discrete choice (44--100\%), causal inference (53--93\%) and panel data (50--100\%) show the widest variation across models, mostly because of Gemini~2.5~Flash and Llama~4~Scout.  Llama~4~Scout has the lowest adequate rate (56.2\%) and is weakest on regression (33\%) and messy data (25\%): for a quarter of the prompts it runs no tool.\footnote{For 24 of its 96 prompts Llama~4~Scout ran no tool: 15 replies were empty and nine were text, three of these writing a tool call out instead of making it. With version 0.7.1 the model reached 7.3\%: in 88 of its 96 answers it wrote the tool call out as JSON text instead of using the API's tool-calling interface. A probe outside the evaluation harness (\code{results/v0.7.2/probe/} in the supplementary materials) traced this to the system prompt of version 0.7.1, which showed its examples in a call-like notation: offered five tools with that prompt, the model wrote the call as JSON text for all four test prompts; with the revised prompt of version 0.7.2, it issued native tool calls for all four. The other five models moved by at most 5.2~percentage points between the two versions, none of them down. With version 0.1.0, whose system prompt differed again, Llama~4~Scout reached 50.0\%.}
  Supplementary Appendix~\ref*{app:e2e-eval} provides per-category breakdowns for all six models.

Table~\ref{tab:e2e-results} shows the single-turn evaluation per prompt clarity level.  

\begin{table}[htbp]
\centering
{\small
\begin{tabular}{lrrrrr}
\toprule
 & Adequate & Tool & \multicolumn{3}{c}{Adequate by clarity} \\
\cmidrule(lr){4-6}
Model & rate (\%) & accept.\ (\%) & Precise & Moderate & Vague \\
\midrule
Claude Haiku 4.5   & 93.8 & 95.8 & 100.0 & 100.0 & 81.2 \\
GPT-4.1 Mini       & 89.6 & 92.7 & 96.9 & 100.0 & 71.9 \\
Claude Sonnet 4.6  & 86.5 & 95.8 & 93.8 & 90.6 & 75.0 \\
Ministral 3B       & 84.4 & 87.5 & 96.9 & 93.8 & 62.5 \\
Gemini 2.5 Flash   & 71.9 & 75.0 & 90.6 & 65.6 & 59.4 \\
Llama 4 Scout      & 56.2 & 62.5 & 75.0 & 53.1 & 40.6 \\
\bottomrule
\end{tabular}}
\caption{Single-turn evaluation by prompt clarity (96 prompts per model).
Adequate $= \geq 62.5\%$ of maximum score. Tool accept.\ includes exact
matches and acceptable alternatives. Clarity columns show \% adequate at
each level. \pkg{prompt2analytics}~0.7.2; all models via OpenRouter,
November~2026. All evaluations at
temperature~$=0$. Tool definitions auto-generated from MCP router schemas
(119~Tier-1 tools).}
\label{tab:e2e-results}
\end{table}

The evaluation goes in the expected direction: every model does worse on vague prompts than on precise ones, while moderate prompts, which still name the variables, come close to precise ones for most models (100\% for Claude Haiku~4.5 and GPT-4.1~Mini). The degradation due to vagueness of the prompt varies by LLM. Claude Haiku~4.5 and Claude Sonnet~4.6 degrade most gracefully (by 19~percentage points, from 100\% to 81\% and from 94\% to 75\%), while Ministral~3B and Llama~4~Scout degrade most steeply (by 34~points, from 97\% to 62.5\% and from 75\% to 41\%).  These results once again underline a point already made in Section~\ref{sec:defining}: \pkg{prompt2analytics} is built for users who understand data analytics and know what they want to do with their data. 


\subsection{Error patterns}

Next, we want to better understand where the errors occur and what they mean for the user. We want to point to two particularly relevant failure patterns: First, when the LLM selects an inappropriate statistical method, the system proceeds with the selected method and returns results.  Common patterns include ambiguous specifications (``regression with firm effects'' could invoke OLS, fixed effects, or random effects), similar method confusion (VAR/VECM/VARMA), and requests for unimplemented methods that the LLM then maps to superficially similar available tools. As the results above demonstrate, the clearer the instructions, the less likely these errors are to occur.


Second, even when the correct method is selected, the LLM may still extract incorrect parameters. Manual inspection of recorded tool calls across all evaluated models reveals a specific error hierarchy in this regard: \emph{Core parameters} (dependent variable, independent variables, entity and time identifiers) are usually correct when the tool itself is correct, though ambiguous prompts can lead to dependent variable confusion (e.g., ``investment'' vs.\ ``value'' when both are plausible).  \emph{Structural parameters} (panel identifiers, time variables, treatment indicators) are correct in the large majority of cases, with occasional confusion when column names are ambiguous (e.g., ``id'' could be an entity or observation identifier). However, \emph{optional specification parameters} are often the source of errors. For example, a model may select \code{regression\_ols} with the right \code{y\_col} and \code{x\_cols} but omit the \code{robust} option, falling back on the tool's default (HC1). Not unexpectedly, omission rates for optional parameters vary by model size: larger frontier models extract optional parameters more reliably than small models (e.g., Ministral~3B).\footnote{Overall, for frontier models (GPT-4.1~Mini, Sonnet~4.6), tool acceptance rates exceed 92\% and parameter extraction given a correct tool succeeds roughly 90\% of the time (Table~\ref{tab:e2e-results}).}%

Note that these omissions typically result nevertheless in a valid analysis that differs only in secondary specification choices (e.g., HC1 instead of HC3 robust standard errors, or default bandwidth instead of a user-specified bandwidth for kernel regression).  This means the practical consequence of parameter extraction errors is usually a reasonable alternative specification rather than a wrong analysis. In any case, users should still verify that the specification matches their intent. As for the selection of the method, explicit phrasing (``with HC1 robust standard errors'') also helps to get more reliable extraction of parameters than implicit/vague expectations (``with robust standard errors'').

Finally, users can, of course, inspect the tool call before execution, correct misselected methods or missing parameters, and iterate. Moreover, we are confident that these error rates will decrease as model providers improve tool-calling capabilities in newer models (at the point of running these evaluations in 2026, this is an active area of research and development at the top AI labs, motivated by the boom of AI agent deployments).

\subsection{Multi-turn evaluation} \label{sec:e2e-eval}

The single-turn evaluation above tests the LLM and backend in isolation. As an evaluation under more practical/realistic conditions, we test the full deployed system, including the browser-based chat interface, SSE streaming, dataset state management, and multi-turn context retention. Specifically, we conduct a browser-based evaluation procedure using automated Chrome interaction with the \pkg{Dioxus} web frontend.

We put together a test set of eight multi-turn chat conversations (labeled MT1 through MT8; 30~total turns). The chat conversations build on distinct and typical data analytics/econometric workflows: OLS with diagnostics (MT1, MT7), panel data pipelines (MT2), time series forecasting (MT3), causal inference (MT4), cleaning of messy data (MT5), discrete choice models (MT6), and cross-dataset comparisons (MT8).  Each turn is scored according to the same four dimensions as the single-turn tests presented above; the scoring was done by an LLM rater (Claude Opus~5.5) applying the rubric, with every reported number checked against \proglang{R}; the author reviewed the scores (see Supplementary Appendix~\ref*{app:e2e-eval}). Due to the extent of this evaluation scheme, we focus exclusively on one of the best-performing models in driving \pkg{p2a} in the previous evaluations, Claude Sonnet~4.6.

Table~\ref{tab:e2e-chrome-mt} shows the main results.\footnote{See Supplementary Appendix~\ref*{app:e2e-eval} for the complete protocol, including dataset specifications, prompts, multi-turn scripts, and the scoring rubric.} The system achieves 230/240 points (95.8\%) with perfect context retention across all 8~conversations. For comparison, the same LLM reaches an adequate rate of 86.5\% in the API-based single-turn evaluation at the same version. The two figures are not on the same scale (a share of rubric points at the web interface's default temperature versus a share of adequate responses at temperature~0), but they indicate that the system does not perform worse in this more realistic setting, where the model can build on the conversation history. 

\begin{table}[htbp]
\centering
{\small
\begin{tabular}{llrrr}
\toprule
ID & Workflow & Turns & Score & \% \\
\midrule
MT1 & OLS + robust SE + diagnostics & 3 & 24/24 & 100.0 \\
MT2 & Panel FE/RE + Hausman & 4 & 31/32 & 96.9 \\
MT3 & Time series ARIMA + forecast & 4 & 31/32 & 96.9 \\
MT4 & Causal: OLS + DiD + IPW & 5 & 35/40 & 87.5 \\
MT5 & Data cleaning + regression & 4 & 32/32 & 100.0 \\
MT6 & Discrete: logit/ordered/NB & 4 & 31/32 & 96.9 \\
MT7 & OLS + diagnostics + robust SE & 3 & 22/24 & 91.7 \\
MT8 & Cross-dataset comparison & 3 & 24/24 & 100.0 \\
\midrule
\textbf{Total} & & \textbf{30} & \textbf{230/240} & \textbf{95.8} \\
\bottomrule
\end{tabular}}
\caption{Chrome multi-turn evaluation: Claude Sonnet~4.6. Evaluated
through the Dioxus web frontend using automated Chrome browser
interaction. Each turn scored on tool selection, parameter extraction,
numerical correctness, and interpretation (max 8 points). Context
retention: 100\% across all conversations.}
\label{tab:e2e-chrome-mt}
\end{table}

Looking at the score in detail per scoring dimension shows where the few lost points fall.  Numerical correctness is perfect (2.00/2.00 on average across all turns): every number the system reports agrees with the \proglang{R} reference. Tool selection (1.97/2.00) and parameter extraction (1.93/2.00) are nearly perfect, and most lost points are in interpretation quality (1.77/2.00). Next, we inspect the evaluation data for the few problematic cases. We find that errors are related to (1)~causal reasoning in the treatment-effect workflow, where the model reached the covariate balance check only after several ill-formed tool calls and, comparing the estimates, preferred the inverse-probability-weighted estimate, which pools the pre- and post-treatment periods, over the difference-in-differences estimate that recovers the true effect (MT4, $-5$~points), (2)~a re-estimation with classical instead of robust standard errors, together with an overstated reading of the heteroskedasticity test (MT7, $-2$~points), and (3)~one imprecise statement each in otherwise correct interpretations of the random-effects, ARIMA and ordered logit results (MT2, MT3, MT6, $-1$~point each).%

In the next section we turn from evaluating how well \pkg{p2a} works as a tool for chat-first data analytics to how efficiently the core methods run (in particular, on ordinary consumer hardware).


\section{Performance and deployment} \label{sec:deployment}

In this section we show performance benchmarks against \proglang{R} and describe fully local deployment configurations where all components (including the LLM) run on the user's machine.

\subsection[Performance comparison with R]{Performance comparison with \proglang{R}}

\proglang{R} is the natural baseline for this comparison.  It is the most widely used environment for the methods \pkg{prompt2analytics} implements, its packages are the reference against which we validate our numerical correctness (Supplementary Appendix~\ref*{app:numerical-validation}), and decades of refinement have made many of its routines highly optimized and extraordinarily well tested.  

The benchmarks time each method in \proglang{R} and in \proglang{Rust} on the same data, together with its memory allocation. The \proglang{R} benchmark script generates every dataset with a fixed seed (seed~=~42) and writes it to CSV, and the \proglang{Rust} harness reads the same files, so both languages estimate on identical data. Each timed call also returns its main outputs, and an output-agreement check decides which timings enter the exhibits: a method enters only if its outputs agree with \proglang{R}'s and both sides time the same computation (this check is not the numerical validation of Supplementary Appendix~\ref*{app:numerical-validation}). The methods that fail it, and why, are listed in Supplementary Table~\ref*{tab:benchmark-excluded}. Importantly, the timings measure only the computation duration; we exclude data loading and process startup times. To ensure a fair apples-to-apples comparison, all speedup figures reported here use $n = 1{,}000$ observations (see Supplementary Appendix~\ref*{app:benchmark-methodology} for the full pipeline covering multiple sample sizes). \proglang{R} benchmarks use canonical reference packages: \fct{lm}/\pkg{sandwich}~\citep{Zeileis:2004, Zeileis+Koell+Graham:2020} for regression, \pkg{plm}~\citep{Croissant+Millo:2008}/\pkg{lfe}~\citep{Gaure:2013} for panel data, \pkg{AER} for IV, \pkg{forecast}~\citep{Hyndman+Khandakar:2008}/\pkg{vars} for time series, and \proglang{R}'s \pkg{stats} for hypothesis tests. Across 129 matched methods at $n = 1{,}000$, the median speedup is 13.2$\times$ (quartiles 5.9$\times$ and 36.6$\times$), with \proglang{Rust} faster for 124 of the 129 (96\%; Figure~\ref{fig:benchmark-histogram}); the full per-method breakdown is reported in Supplementary Appendix~\ref*{app:benchmark-methodology} (Table~\ref*{tab:benchmark-full}).

Speedups vary widely by method category, reflecting how much of each method's cost is per-call overhead versus core numerical computation. \emph{Panel data} methods show large gains. This is likely because the column-based API sidesteps the repeated formula evaluation and factor expansion that \proglang{R}'s more expressive interface performs on each call: random effects (64.4$\times$), Hausman test (51.2$\times$), fixed effects (32.4$\times$), and HDFE (23.0$\times$). \emph{Time series} gains are smaller: VAR (26.8$\times$), MSTL (4.7$\times$), ARIMA$(1,1,1)$ (2.2$\times$), and STL (1.3$\times$), while \pkg{changepoint}'s PELT is faster in \proglang{R} (0.55$\times$). \emph{Statistical tests} have a median speedup of 12.6$\times$: $t$~tests sit at the median (12.6$\times$), while Kolmogorov-Smirnov (6.6$\times$) and Shapiro-Wilk (4.3$\times$) are closer to parity. \emph{Regression} methods sit in the middle of the distribution, e.g., OLS (21.8$\times$), OLS with HC3 standard errors (18.0$\times$), LOESS (7.6$\times$), and nonlinear least squares (2.1$\times$); GLS with a fixed AR(1) coefficient is an outlier (258$\times$), because \fct{gls} forms the $n \times n$ correlation matrix of the AR(1) errors. \emph{Causal inference} gains include IV/2SLS (17.0$\times$), difference-in-differences (26.5$\times$) and staggered difference-in-differences (46.7$\times$); extended TWFE (about 650$\times$, against \pkg{etwfe} with its \fct{emfx} aggregation) and the synthetic control method (about 16{,}000$\times$) are the outliers; in a profile of \pkg{Synth}'s \fct{synth} at this size, 97\% of the time is spent in \pkg{kernlab}'s interior-point solver \fct{ipop}, called inside \pkg{optimx}'s Nelder-Mead search over the predictor weights (66\% at $n = 100$). \emph{Survival analysis} gains are moderate: log-rank (15.3$\times$), Cox PH (6.9$\times$), and Kaplan-Meier (6.0$\times$). \emph{Machine learning} methods show the most modest gains overall (median 2.3$\times$): K-means (10.4$\times$) and PCA (5.9$\times$) are the exceptions, whereas DBSCAN (0.5$\times$) is faster in \proglang{R}, reflecting the competitiveness of \proglang{R}'s underlying \proglang{C} implementation of this algorithm, and PAM k-medoids (0.84$\times$) and t-SNE (0.96$\times$) are close to parity. Overall, \proglang{R} is faster for 5 of the 129 methods: the Kalman filter, DBSCAN, PELT changepoint detection, k-medoids and t-SNE.\footnote{The complete benchmark results are in Supplementary Appendix~\ref*{app:benchmark-methodology}; reproduction instructions are in Supplementary Appendix~\ref*{app:reproducibility}.}%

\begin{figure}[htbp]
\centering
\IfFileExists{figures/benchmark_histogram.pdf}{%
  \includegraphics[width=\textwidth]{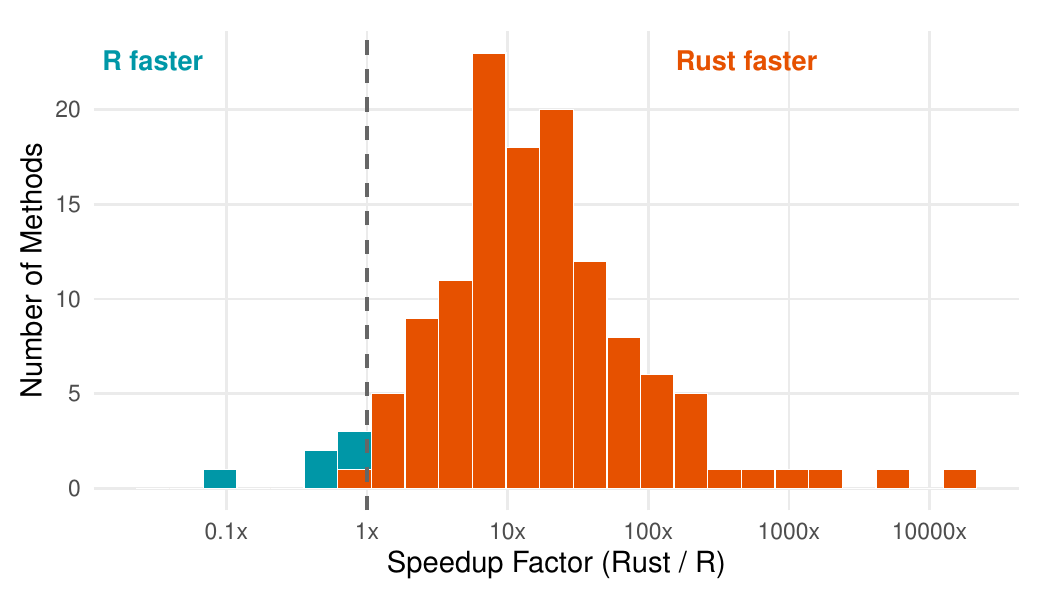}%
}{%
  \fbox{\parbox{\textwidth}{\centering\vspace{3cm}%
    [Figure: benchmark\_histogram.pdf]\\%
    Generate with: \texttt{Rscript paper/code/generate\_paper\_figures.R}%
    \vspace{3cm}}}%
}
\caption{Distribution of \proglang{Rust}/\proglang{R} speedup factors across 129 matched methods
at $n = 1{,}000$ (log scale). The vertical line at
1$\times$ indicates parity; values to the right indicate \proglang{Rust}
faster, values to the left indicate \proglang{R} faster.}
\label{fig:benchmark-histogram}
\end{figure}

The performance advantages stem from \proglang{Rust}'s ownership system (stack allocation and in-place mutation without garbage collection), the \pkg{faer} library's SIMD-optimized linear algebra, the column-based API that eliminates formula parsing, and the single-language design that avoids data serialization between components. \pkg{prompt2analytics} performs best on computationally intensive iterative methods (panel fixed effects, treatment effect estimators, causal inference, robust standard errors) where compile-time optimizations and memory efficiency compound across iterations. For machine learning methods dominated by optimized C code (DBSCAN, t-SNE), \proglang{R}'s compiled implementations provide competitive performance.

\paragraph{Memory efficiency.}
Beyond execution time, \proglang{Rust}'s deterministic memory management reduces heap allocation. Across the 121 matched methods at $n = 1{,}000$ for which both sides record an allocation, \proglang{Rust} allocates less memory than the equivalent \proglang{R} call for 108, with a median ratio of 4.8$\times$ (quartiles 2.1$\times$ and 16.9$\times$). By module, the largest savings appear in discrete choice (22.2$\times$), treatment effect (20.7$\times$) and time series methods (6.5$\times$), where \proglang{R}'s formula interface and model-frame construction create intermediate copies that \proglang{Rust}'s ownership model avoids; machine learning is the exception, where \proglang{Rust} allocates more for some methods (DBSCAN in particular).
 Table~\ref{tab:memory-summary} shows the memory comparison by module; a per-method comparison of absolute allocations is plotted in Supplementary Appendix~\ref*{app:benchmark-methodology} (Figure~\ref*{fig:benchmark-memory}).

\begin{table}[htbp]
\centering
\renewcommand{\arraystretch}{1.15}
{\small
\begin{tabular}{lrrrr}
\toprule
Module & Methods & Median R alloc. & Median Rust alloc. & Median ratio \\
\midrule
Discrete & 9 & 8.5 MB & 165.7 KB & 22.2$\times$ \\
Treatment & 10 & 7.6 MB & 349.0 KB & 20.7$\times$ \\
Time Series & 12 & 814.2 KB & 143.5 KB & 6.5$\times$ \\
Causal & 8 & 1.6 MB & 269.1 KB & 5.2$\times$ \\
Panel & 9 & 1.5 MB & 324.7 KB & 4.7$\times$ \\
Regression & 14 & 1.0 MB & 227.6 KB & 4.1$\times$ \\
Survival & 5 & 842.9 KB & 320.9 KB & 4.1$\times$ \\
Stats & 45 & 228.8 KB & 39.4 KB & 3.9$\times$ \\
ML & 11 & 4.0 MB & 7.7 MB & 1.5$\times$ \\
\midrule
\textbf{Overall} & \textbf{123} & 829.9 KB & 176.2 KB & \textbf{4.8$\times$} \\
\bottomrule
\end{tabular}}
\caption{Memory allocation comparison by module (at $n = 1{,}000$). Shows median per-call allocation for R and Rust, and the ratio (R / Rust). Methods for which \pkg{bench} records 0 bytes of R allocation are left out as unmeasured.}
\label{tab:memory-summary}
\end{table}

\pkg{p2a-core} also provides optional GPU acceleration via cuBLAS and cuSOLVER.\footnote{This feature is currently limited to NVIDIA GPUs via CUDA; extension to other backends (e.g., Vulkan compute, Metal) is left for future work.} The \code{cuda} feature flag enables GPU code paths at compile time and it is not included in our default build of \pkg{p2a}. If the library is compiled with the CUDA feature enabled, at runtime, a singleton context attempts CUDA initialization and falls back silently to CPU if no CUDA-capable device is available. That is, users do not need to change the way they interact with \pkg{p2a} to use the GPU acceleration route.

Note that not all operations can benefit from GPU-based computation. Transfer overhead between ordinary memory and GPU memory dominates for small problems. Moreover, bandwidth-bound operations (e.g., matrix-vector products) can be faster on CPU even for large $n$. The dispatch logic therefore checks two conditions before routing to GPU: a minimum problem dimension (e.g., $k \geq 30$ columns for $\bm{X}'\bm{X}$) and a minimum computational intensity (e.g., $nk^2 \geq 2 \times 10^7$). Both thresholds are configurable via environment variables, allowing users to adjust them for their specific hardware. A shape guard additionally prevents GPU dispatch for tall-skinny matrix multiplications, where the CPU path is substantially faster. All of this comes from our rather modest testing rounds on GPU capabilities. It is quite possible that the GPU route can be further optimized.

Table~\ref{tab:gpu-ops} summarizes the operations with GPU code paths and observed speedups on an NVIDIA DGX~Spark (Grace Blackwell, 128~GB unified memory; i.e., a small AI desktop computer). We observe the largest speedups in $\bm{X}'\bm{X}$ computations (up to 7$\times$ for $k \geq 100$) and in PCA via the covariance path (up to 13$\times$ for tall matrices). K-means distance computation and sandwich estimators for heteroskedasticity-robust standard errors see more modest improvements of 2--3$\times$.

\begin{table}[htbp]
\centering
{\small
\begin{tabular}{lp{4.7cm}rl}
\toprule
Operation & Use in & Speedup & Condition \\
\midrule
$\bm{X}'\bm{X}$ (DGEMM) & OLS, panel FE/RE, IV, robust SEs & 2--7$\times$ & $k \geq 30$ \\
PCA covariance & Dimensionality reduction & 4--13$\times$ & $n > 4k$ \\
K-means distances & Clustering & 2--3$\times$ & $d \geq 20$ \\
Sandwich $\bm{X}'\bm{\Omega X}$ & HC0--HC3 robust SEs & 2--3$\times$ & $k \geq 30$ \\
\bottomrule
\end{tabular}}
\caption{GPU-accelerated operations and observed speedups. Measured on
NVIDIA DGX~Spark (Grace Blackwell, unified memory); speedups are relative
to the CPU path on the same machine (ARM~Cortex-X925 with OpenBLAS).
Results will differ on discrete GPUs where host--device transfer costs are
higher.}
\label{tab:gpu-ops}
\end{table}

\subsection{Fully local deployment} \label{sec:local}

Many potential use cases of modern data analytics, particularly in businesses, require complete data privacy. Therefore, \pkg{p2a} also offers a fully local configuration  that runs all components on the user's machine via Ollama~\citep{Ollama} (see Supplementary Appendix~\ref*{app:deployment} for platform-specific installation instructions).

The evaluation results discussed above (Section~\ref{sec:evaluation}) help the user to select the right model for a local configuration. From our practical experience so far and from looking at those evaluations, we recommend Ministral~3B (84.4\% adequate) as a good starting point for most local deployment situations (as of mid-2026). With only 3~billion parameters, it runs on virtually any modern laptop, requiring approximately 6~GB VRAM for GPU inference, or CPU-only with 8~GB RAM. The 7--8B parameter class offers a practical middle ground, fitting on consumer GPUs with 8+ GB VRAM (e.g., NVIDIA RTX 3070/4070) or Apple M-series Macs with 16~GB unified memory. 

For a local setup, further note that one must also budget RAM for dataset operations. A typical configuration analyzing 100,000 observations with a 7B model requires approximately 8--10~GB total RAM; a minimal laptop setup (Ministral 3B, small datasets) works within 16~GB. 

To further facilitate setting up and running \pkg{p2a} fully locally, Supplementary Appendix~\ref*{app:hardware-requirements} (Table~\ref*{tab:models}) summarizes model options with hardware requirements and recommended use cases. In addition, Supplementary Appendix~\ref*{app:hardware-requirements} provides detailed RAM requirements by dataset size (Table~\ref{tab:hardware-data}) and system configurations for common deployment scenarios (Table~\ref{tab:hardware-summary}).

%


\section{Discussion} \label{sec:discussion}

In this paper we described chat-first data analytics: separating interpretation from computation, pre-validating methods rather than generating code, and keeping data local. We implemented the approach in \pkg{prompt2analytics}, a \proglang{Rust} library of 143 methods, the core of which is pinned to \proglang{R} reference implementations, exposed through MCP.
 The evaluation shows that tool selection works well: the deployed multi-turn system reaches 95.8\% accuracy (Claude Sonnet~4.6, 230/240 points across eight conversational workflows), with the remaining single-turn errors primarily concentrated in edge cases requiring fine distinctions between related methods.

There are several limitations that users need to be aware of. When the correct tool is selected, manual inspection of recorded tool calls shows that core parameters are almost always correct; the main imprecision is omission of optional arguments that fall back on default values. Thus, users should verify that the system ran the analysis they intended, not merely that it selected the right method. While our method coverage is already broad, potentially important methods are not covered, among them Bayesian inference, Heckman selection, and structural equation modeling (see Table~\ref{tab:method-coverage} in Supplementary Appendix~\ref*{app:best-practices} for a more thorough list of gaps). Another important limitation is that data are loaded entirely into memory (locally), limiting applicability to datasets that fit in RAM. Users should also be aware that because the MCP schema uses semantic versioning (currently 0.x), the API may change as the software matures. To this end, we follow a conservative deprecation policy: tool names and required parameters will not be removed or renamed without a major version increment; new optional parameters can be added in minor releases.  Tool call transcripts from the examples in this paper will remain valid in all 0.x releases.  

Taken together, we see these limitations as suggesting clear directions for future work. Reducing the omission of optional parameters would narrow the gap between correct tool selection and fully specified analysis execution. Possible approaches in this direction include, for example, structured output constraints, two-pass verification in which the model checks its own extraction before execution, and richer schema descriptions that make optional parameters more salient. Of course, we cannot know, at the time of writing this paper, whether advancements in tool-calling capabilities of LLMs released in the near future would anyway mitigate the issues we have observed regarding correct tool and parameter selection. Another interesting area for future work, particularly when combined with an extension of the methods coverage, would be an additional layer of method correctness validation. The current implementation already comes with two complementary layers: numerical comparison against \proglang{R} reference implementations (this, of course, assumes that the existing \proglang{R} implementations are correct), and Monte Carlo validation of key statistical properties. Property-based testing could be a promising third layer that builds on QuickCheck-style checks \citep{claessen2000quickcheck} of algebraic invariants (e.g., residuals orthogonal to regressors) across automatically generated randomized inputs.

Another direction of future (community) work: Foreign function interfaces to \proglang{R} and \proglang{Python} would let users call the \proglang{Rust} implementations from more familiar environments. We chose a standalone architecture because the primary interface is the MCP server (i.e., a long-running process that any LLM client can connect to), which does not fit naturally into \proglang{R}'s package model. However, wrappers for giving \proglang{R} and \proglang{Python} users direct access to the compiled implementations might be an interesting avenue to explore. Interestingly, tool-calling infrastructure now available in those ecosystems, such as Posit's \pkg{ellmer}~\citep{ellmer}, points in the same direction: an \proglang{R} wrapper could register the validated method library directly as LLM-callable tools within the chat interfaces \proglang{R} users already work with.

Even with these extensions, we see our system's role as complementary. \pkg{prompt2analytics} is not a replacement for analytics packages/libraries in \proglang{R}, \proglang{Stata}, or \proglang{Python}. We rather see it now in another, niche area: users who know what analysis they want but not which software command produces it. A researcher fluent in \proglang{R} has no need for a conversational interface to OLS; a policy analyst who has never used \proglang{R} might. For users who outgrow the conversational interface, every tool call maps to a public function that can be called directly from \proglang{Rust} or, once foreign function interfaces are available, from \proglang{R} and \proglang{Python}. It should, however, be considered a substitute for the kind of ``vibe analytics'' in chatbots such as ChatGPT that we have outlined in the introduction.

As for maintenance, we use the same AI-assisted development tools that motivate the project to also address this: coding agents implement new methods, write validation tests, update dependencies, and respond to bug reports filed as GitHub issues. This workflow produced the majority of the current implementation, but it should not be mistaken for ``vibe coding,'' in which generated code is accepted on plausibility. How a method is drafted is immaterial to whether it enters the library, because we aim for gating it deterministically: every implementation must reproduce established \proglang{R} (or other established) reference results within pre-specified tolerances, pass Monte Carlo checks of its statistical properties, clear continuous integration, and survive human review of the pull request before merging. Also, we expect maintenance to scale sublinearly with method count because new methods reuse established patterns (the \code{LinearEstimator} trait, shared matrix operations, the MCP handler template), and because we have already extensively tested and improved the validation steps and test harnesses in preparation for this paper. The project is open-source under a dual MIT/Apache-2.0 license; community contributions are held to the same requirements.

More broadly, we think that the chat-first approach exemplifies a pattern that is applicable beyond econometrics: using language models as interpreters between human intent and specialized software~\citep{Yao+etal:2023,Schick+etal:2023}. Any domain where users express goals in natural language and systems execute well-defined operations (laboratory automation, geographic information systems, circuit simulation) could in essence adopt the same architecture, particularly as structured protocols like MCP~\citep{MCP:2024} standardize the interface between models and tools.

Our contribution should also be seen in light of the rapidly evolving LLM landscape. Our end-to-end evaluation shows already adequate rates of 56--94\% across six models in single-turn mode. And our Chrome multi-turn evaluation demonstrates that the deployed system with much richer context, such as conversation history, and iterative refinement, achieves 95.8\% accuracy (230/240 points) with Claude Sonnet~4.6. This at least suggests that LLMs considered top-notch in early 2026 make \pkg{p2a} already now useful and practical. Likely, this is going to further improve with newer models. Our evaluation harness and test cases are open-source, so new models can be benchmarked as they appear. Importantly, improving LLM capability does not undermine the architecture; it strengthens it.  Better models will reduce parameter omission issues on our side, but are also likely to make code-generation approaches more reliable. Either way, we think that the benefits of pre-validation and data locality are orthogonal to model quality.  Even if future models generate flawless code, users who require auditable, reproducible analyses on local data would still benefit from fixed, validated tool implementations.

Finally, we want to highlight that the viability of local LLM deployment shown in Section~\ref{sec:deployment} has implications beyond data privacy. If small models can reliably select among pre-implemented methods, chat-like interfaces to scientific software become possible without a cloud connection. This extends the separation principle we've put forward in this paper to settings where code-generation approaches would require both model capability and network access that may not be available. Again, note that the 84\% adequate rate achieved by a 3B-parameter model reflects a snapshot of a rapidly moving landscape. Open-source model capabilities for structured tasks such as tool selection and schema-conformant parameter extraction have improved substantially with each generation, within months rather than years. The architecture described here is thus designed to benefit directly from these improvements: better models translate immediately into higher accuracy without any changes to the validated computation layer. The broader implication is that advances in LLMs need not require placing more trust in ad-hoc AI-generated code. Chat-first analytics instead can use increasingly capable models where their flexibility is most valuable (i.e., interpreting human intent) while keeping computation in a layer that can be independently validated, inspected, and reproduced.


%


\bibliographystyle{jss}
\bibliography{references}

\qameappendix

\section{Best practices and coverage gaps} \label{app:best-practices}
\setcounter{table}{0} \setcounter{figure}{0}

This appendix provides practical guidance for effective use of \pkg{prompt2analytics} and documents method coverage gaps.

\subsection{Pre-analysis checklist}

Before running an analysis through \pkg{prompt2analytics}, users should be familiar with the data and methods to use. Specifically:
\begin{enumerate}
\item \emph{Method availability}: Confirm the required method is implemented. Table~\ref{tab:method-coverage} documents coverage gaps; Appendix~\ref{app:implementation} provides method-specific caveats.
\item \emph{Data requirements}: Verify the dataset meets method assumptions. Panel methods require entity and time identifiers; instrumental variables (IV) require instruments; difference-in-differences (DiD) requires treatment and time indicators.
\item \emph{Variable naming}: Use clear, unambiguous column names. The LLM extracts variable names from natural language; names like \code{x1} or \code{var\_1} are more error-prone than \code{wage} or \code{education}.
\item \emph{Specification clarity}: Specify methods explicitly when precision matters. ``Estimate a within-transformation fixed effects model with clustered standard errors at the firm level'' yields more reliable results than ``run a regression with firm effects.''
\end{enumerate}

\subsection{Recommended workflows}

The system is most effective for:
\begin{itemize}
\item \emph{Exploratory analysis}: Quickly testing specifications before committing to a formal analysis pipeline.
\item \emph{Teaching and learning}: Students can explore econometric methods conversationally while seeing which tools and parameters are invoked.
\item \emph{Rapid prototyping}: Researchers can iterate on model specifications in natural language before writing production code.
\item \emph{Verification}: Cross-checking results from other software by running the same analysis through an independent implementation.
\end{itemize}

\noindent Users should prefer \proglang{R}, \proglang{Stata}, or \proglang{Python} when methods are unavailable (Bayesian inference, Heckman selection), maximum performance is critical (\pkg{fixest} outperforms for high-dimensional fixed effects (HDFE) at scale), reproducibility requires code scripts, or publication-quality visualizations are needed.

\subsection{Method coverage gaps}

Table~\ref{tab:method-coverage} lists unimplemented or partially implemented method categories with recommended alternatives.

\begin{table}[htbp]
\centering
{\small
\begin{tabular}{p{3.5cm}p{5cm}p{4cm}}
\toprule
Method Category & Status & Recommended Alternative \\
\midrule
Bayesian inference & Not implemented & \proglang{R}: \pkg{rstanarm}, \pkg{brms}; \proglang{Python}: \pkg{PyMC} \\
Heckman selection & Not implemented & \proglang{R}: \pkg{sampleSelection}; \proglang{Stata}: \code{heckman} \\
Conley spatial SEs & Not implemented & \proglang{R}: \pkg{fixest}, \pkg{lfe} \\
Seasonal ARIMA (SARIMA) & Not implemented (STL/MSTL decompose seasonal series) & \proglang{R}: \pkg{forecast} \\
Quantile IV & Not implemented & \proglang{R}: \pkg{quantreg} \\
Structural equation modeling & Not implemented & \proglang{R}: \pkg{lavaan} \\
\addlinespace
Weak instrument inference & $F$-stat only; no Stock-Yogo CVs & \proglang{R}: \pkg{ivmodel}, \pkg{AER} \\
\bottomrule
\end{tabular}}
\caption{Method coverage gaps. Lists unimplemented or partially implemented
method categories with recommended alternatives in \proglang{R},
\proglang{Stata}, or \proglang{Python}.}
\label{tab:method-coverage}
\end{table}

\noindent Users encountering these gaps should consult the listed alternatives; future releases aim to address Bayesian inference and Heckman selection as priorities.

\section{Deployment guide} \label{app:deployment}
\setcounter{table}{0} \setcounter{figure}{0}

This appendix summarizes the main installation paths, the MCP client configuration, and the hardware requirements referenced from Section~\ref*{sec:deployment}. Full platform-specific instructions (Linux, macOS, Windows/WSL2, Docker) are maintained in the repository's \code{README.md} at \url{https://github.com/umatter/prompt2analytics}.

\subsection{Installation}

Three installation paths cover most deployments:

\begin{enumerate}
\item \emph{Pre-compiled desktop application.} The GitHub release \code{v0.7.1} provides the desktop application, which embeds the server, as an AppImage and a Debian package for Linux and a disk image for macOS on Apple silicon. No toolchain is required.
\item \emph{Building from source.} Requires a recent \proglang{Rust} toolchain (installed via \code{rustup}) plus, on Linux, the OpenBLAS and OpenSSL development headers (on Ubuntu/Debian: \code{apt-get install} \code{libopenblas-dev} \code{libssl-dev} \code{pkg-config} \code{build-essential} \code{clang}); on macOS, \code{brew install openblas}; on Windows, build under WSL2. Then:

\begin{Code}
git clone --branch v0.7.1 https://github.com/umatter/prompt2analytics.git
cd prompt2analytics
cargo build --release -p p2a-cli   # CLI; binary at target/release/p2a
cargo build --release -p p2a-mcp   # MCP server
\end{Code}

\item \emph{Docker.} The repository's Compose configuration builds and runs the backend without a local toolchain; the \code{with-ollama} profile additionally starts an Ollama service for fully local inference:

\begin{Code}
docker compose up --build                        # backend only
docker compose --profile with-ollama up --build  # backend + local LLM
curl http://localhost:8080/health                # verify
\end{Code}

\end{enumerate}

\subsection{MCP client configuration}

For Claude Desktop, add to \code{claude\_desktop\_config.json}:

\begin{Code}
{
  "mcpServers": {
    "prompt2analytics": {
      "command": "/path/to/p2a-mcp",
      "args": ["--transport", "stdio"]
    }
  }
}
\end{Code}

\noindent Other MCP-compatible clients (Cursor, Windsurf, custom agents) use the same \code{--transport stdio} interface. For HTTP-based integration, start the server with \code{--transport http --port 8080}.

\subsection{Hardware requirements for data processing}
\label{app:hardware-requirements}

Table~\ref{tab:models} summarizes locally deployable model options with hardware requirements and recommended use cases (see Section~\ref*{sec:local} in the main article). Llama 4 Scout is a mixture-of-experts model with 17B active parameters out of 109B in total. The two additional options in the lower panel of the table were not part of our evaluation; their recommended uses rest on external tool-calling evaluations.

\begin{table}[htbp]
\centering
\begin{tabular}{lrrrrl}
\toprule
Model & Params & Storage & RAM & Adeq.\ (\%) & Recommended for \\
\midrule
\multicolumn{6}{l}{\textit{Evaluated models (locally deployable via Ollama)}} \\
Llama 4 Scout   & 17B & 12 GB & 16 GB & 56.2 & Simple single-turn analyses \\
Ministral 3B    & 3B      & 2.0 GB & 6 GB  & 84.4 & General local use \\
\midrule
\multicolumn{6}{l}{\textit{Additional local options (not in our evaluation)}} \\
Llama 3.3 70B   & 70B  & 40 GB & 48 GB & --- & Multi-turn workflows \\
Qwen 2.5 7B     & 7B   & 4.4 GB & 8 GB  & --- & Balanced accuracy \\
\bottomrule
\end{tabular}
\caption{Local deployment: models, hardware, and use cases. Adequate rate
from the 96-prompt end-to-end evaluation (Section~\ref*{sec:evaluation} in
the main article). Storage refers to Q4\_K\_M quantization (4-bit). RAM is
memory during inference, typically 1.5--2$\times$ storage due to KV cache
and computational buffers.}
\label{tab:models}
\end{table}

Beyond LLM memory, users must budget RAM for dataset operations. \proglang{Rust} processes data in compact columnar format via \pkg{polars}. The primary memory consumers are design matrices ($8nk$ bytes for $n$ observations and $k$ predictors), covariance matrices ($8k^2$ bytes), bootstrap samples ($8kB$ bytes for $B$ replications), and panel transformations (approximately equal in size to the original dataset).

\begin{table}[htbp]
\centering
{\small
\begin{tabular}{lrrrl}
\toprule
Rows & File size & Base RAM & Matrix ops & Notes \\
\midrule
1,000 & $<$1 MB & 50 MB & +20 MB & Standard laptop \\
10,000 & 1--10 MB & 100 MB & +100 MB & Standard laptop \\
100,000 & 10--100 MB & 500 MB & +500 MB & Consumer hardware \\
1,000,000 & 100 MB--1 GB & 2 GB & +2 GB & Workstation \\
10,000,000 & 1--10 GB & 10 GB & +8 GB & High-memory system \\
\bottomrule
\end{tabular}}
\caption{RAM requirements for data processing. Peak memory during analysis,
assuming typical econometric datasets with 10--50 columns.}
\label{tab:hardware-data}
\end{table}

For combined LLM and data processing, sum the requirements from Tables~\ref{tab:models} and \ref{tab:hardware-data}. A typical configuration analyzing 100,000 observations with a 7B model requires approximately 8--10~GB total RAM. Table~\ref{tab:hardware-summary} provides system recommendations for common deployment scenarios.

\begin{table}[htbp]
\centering
{\small
\begin{tabular}{llrrr}
\toprule
Scenario & Model & RAM & GPU VRAM & Storage \\
\midrule
Minimal (laptop) & Ministral 3B & 16 GB & 6 GB & 5 GB \\
Consumer (desktop) & Llama 4 Scout & 16 GB & 12 GB & 15 GB \\
Professional & Llama 3.3 70B & 64 GB & 48 GB & 50 GB \\
Server (large data) & Cloud API & 32 GB & --- & 2 GB \\
\bottomrule
\end{tabular}}
\caption{System configurations by deployment scenario. RAM includes both
LLM and data processing headroom. GPU requirements assume CUDA-capable
NVIDIA cards; AMD and Intel GPUs are supported via Ollama's ROCm and OneAPI
backends.}
\label{tab:hardware-summary}
\end{table}

\noindent For the simplest setup, the Docker configuration (Appendix~\ref{app:deployment}) bundles all dependencies, including a local model served via Ollama, and requires no local toolchain installation.

\section{Privacy and security} \label{app:privacy}
\setcounter{table}{0} \setcounter{figure}{0}

This appendix documents data transmission behavior and security considerations.

\subsection{Data transmission and logging}

Table~\ref{tab:data-transmission} lists operations that may transmit data beyond the local machine when using cloud LLM providers.

\begin{table}[htbp]
\centering
{\small
\begin{tabular}{l>{\raggedright\arraybackslash}p{6cm}l}
\toprule
Operation & Data Transmitted & Risk Level \\
\midrule
Dataset load & Column names, types, row count, null percentages & Low \\
Data preview (head/tail/sample) & Actual row values (\code{n} rows; default 5, not capped) & High \\
Data profiling & Frequent values, min/max, examples & Medium \\
Statistical estimation & Coefficients, SEs, test statistics & Low \\
Per-observation output & Fitted values, residuals, cluster labels, or series slices (\code{regression\_loess}, \code{descriptive\_isoreg}, \code{ml\_cutree}, \code{timeseries\_window}) & Medium \\
Outlier detection & Specific observation values & Medium \\
Error messages & May include problematic values & Low \\
\bottomrule
\end{tabular}}
\caption{Data transmission by operation type. Applies only when using
cloud LLM providers; local deployment via Ollama eliminates all external
data transmission.}
\label{tab:data-transmission}
\end{table}

The pattern behind Table~\ref{tab:data-transmission} is that risk scales with how much raw data an operation must place into the model's context. Statistical estimation is low-risk because only aggregate results (coefficients, standard errors, test statistics) enter the conversation, and the schema-level metadata transmitted at dataset load is similarly limited. The exception is the small set of tools whose natural output is per-observation: \code{regression\_loess} returns the full vectors of fitted values and residuals, which together reproduce the outcome variable; \code{descriptive\_isoreg} and \code{ml\_cutree} return truncated per-observation fitted values and cluster labels; and \code{timeseries\_window} returns the requested slice of the series. For sensitive data these should be treated like preview operations. Preview and profiling operations are the main exposure: they show actual cell values or representative examples to the model and should be used sparingly, or only under local deployment, when data are sensitive. Error messages sit in between; they are aggregate by design but may echo the specific values that triggered the error.

What is actually transmitted can be verified rather than assumed. Audit logging of all MCP tool calls is enabled with:

\begin{Code}
p2a-mcp --transport stdio --log-level debug --log-file audit.log
\end{Code}

\noindent The log records the timestamp, tool name, parameters (excluding bulk data), and a result summary for every call; reviewing it confirms that no unexpected data transmission occurs.

\subsection{Network and security}

Local-only operation can be tested empirically. With the language model served by Ollama (\code{ollama serve}) and outbound connections blocked at the firewall (\code{sudo ufw default deny outgoing}), a complete analysis should still succeed, because no component of the fully local configuration requires network access; restoring the network afterwards (\code{sudo ufw default allow outgoing}) returns the machine to its normal state. If an analysis fails under this test, some component---typically the LLM client configuration---is still pointing at a cloud endpoint.

Beyond network isolation, standard precautions apply. Untrusted data files deserve particular caution: column names and cell values enter the model's context and could carry prompt-injection payloads. When processing sensitive data, users should review the recorded tool calls rather than rely on the conversational summary alone. The filesystem attack surface is limited by design, as the MCP server has no filesystem access beyond explicitly loaded datasets. Finally, installations should be kept up to date, as security patches are released as needed.

The primary mitigation for data privacy concerns remains local LLM deployment via Ollama, which eliminates all external data transmission while maintaining full analytical capability, and is the recommended default for high-security environments.

\section{Reproducibility} \label{app:reproducibility}
\setcounter{table}{0} \setcounter{figure}{0}

This appendix provides detailed instructions for reproducing the results in this paper.

\subsection{Version information}

The benchmarks, the Monte Carlo validation and the line coverage were run on a single machine with the following configuration (the test and token counts and the example outputs, which do not depend on the machine, were produced on a second one):
\begin{itemize}
\item \pkg{prompt2analytics}: 0.7.1 (tag \code{v0.7.1}); requires \proglang{Rust} 1.95 or later and was built with \code{rustc} 1.99.1 (stable). The LLM evaluation of Section~\ref*{sec:evaluation}, single- and multi-turn, was run with version 0.7.2 (tag \code{v0.7.2}), which differs from 0.7.1 in the chat system prompt and in bug fixes outside the tools' interface.
\item \proglang{R}: 4.3.3, linked against the reference BLAS/LAPACK shipped with the operating system (\code{libblas3} 3.12.0), not an optimized BLAS.
\item \proglang{R} packages used as reference implementations: \pkg{plm} 2.6-7, \pkg{lfe} 3.1.1, \pkg{sandwich} 3.1-3, \pkg{fixest} 0.14.2, \pkg{alpaca} 0.3.5, \pkg{forecast} 9.0.2, \pkg{vars} 1.6-1, \pkg{AER} 1.2-17, \pkg{MatchIt} 4.8.0, \pkg{rdrobust} 4.0.0, \pkg{lmtest} 0.9-40, \pkg{car} 3.1-5, \pkg{tseries} 0.10-63, \pkg{MASS} 7.3-60.0.1, \pkg{pscl} 1.5.9, \pkg{survival} 3.5-8, \pkg{nnet} 7.3-19, \pkg{mlogit} 2.0-0, \pkg{nlme} 3.1-164, \pkg{quantreg} 6.1, \pkg{urca} 1.3-4, \pkg{did} 2.5.1, \pkg{DoubleML} 1.0.2, \pkg{tmle} 2.1.1, \pkg{ltmle} 1.3-0, \pkg{Synth} 1.1-10, \pkg{gsynth} 1.4.0, \pkg{spdep} 1.4-2, \pkg{spatialreg} 1.4-3, and \pkg{bench} 1.1.4 for the timings. These are the versions installed for the benchmark run of 19 November 2026 (unchanged since the runs of 1 and 10 November), together with \pkg{etwfe} 0.6.2, which the benchmark script has used since that run; the script (\code{performance/\allowbreak comparisons/\allowbreak r\_comparison/\allowbreak unified\_benchmark.R}) loads 49 packages in all.
 Each \proglang{R} reference case of the validation harness (\code{validation/\allowbreak expected/\allowbreak *.json}) records the \proglang{R} and package versions it was computed with; for the expected-value CSVs of the older validation scripts, package versions were not logged, so some may have been computed with the preceding CRAN release (this applies in particular to \pkg{alpaca}, whose 0.3.5 release was installed after the FEGLM comparison).
\item Hardware and operating system: Intel Core i7-9750H (6 cores, 12 threads), 64~GB RAM, Pop!\_OS 24.04 LTS (Ubuntu-based, Linux 7.2.15).
\item Exhibit regeneration: the complete \fct{sessionInfo} of the run that produced the submitted exhibits is in \code{paper/code/replicate.html}.
\end{itemize}

\subsection{Reproducing the exhibits}

All data-driven figures and tables in the article and in this supplement (three figures, six tables) are regenerated from the result files shipped with the replication materials by the standalone script \code{paper/code/replicate.R}; the rendered run, ending with \fct{sessionInfo}, is \code{paper/code/replicate.html}. The script needs only \proglang{R} and completes in under a minute; it also prints the summary statistics quoted in Section~\ref*{sec:deployment} (median speedup, share of methods where \proglang{Rust} is faster). Two tables are compiled from the software repository rather than generated: the Longley coefficients in Table~\ref{tab:validation-ols} are the values checked by the unit test \code{test\_validate\_ols\_longley} in \code{crates/p2a-core/src/regression/ols.rs} against \proglang{R}'s \fct{lm} on \code{data("longley")} (reference case \code{validation/\allowbreak expected/\allowbreak ols\_longley.json}, computed by \code{validation/\allowbreak r/\allowbreak cases/\allowbreak regression.R}), and the counts in Table~\ref{tab:test-distribution} are obtained by counting \code{\#[test]}-annotated functions, and among them those named \code{test\_validate\_*}, under \code{crates/p2a-core} at tag \code{v0.7.1}.

\subsection{Reproducing benchmarks}

Performance benchmarks can be reproduced using the following protocol:
\begin{enumerate}
\item Install \proglang{R} (4.3.3 was used here) with the packages the benchmark script requires (\pkg{bench}, \pkg{jsonlite}, \pkg{sandwich}, \pkg{lmtest}, \pkg{plm}, \pkg{lfe}); the method-specific packages it uses when they are installed are listed at the top of \code{performance/\allowbreak comparisons/\allowbreak r\_comparison/\allowbreak unified\_benchmark.R}.
\item \proglang{R} phase, in \code{performance/\allowbreak comparisons/}: \code{./run\_unified.sh --r-only} (writes the shared datasets and the \proglang{R} timings; the script sets \pkg{fixest} and \pkg{data.table} to one thread, and \proglang{R} is linked to the single-threaded reference BLAS).
\item \proglang{Rust} phase, in a checkout of the software at the pinned tag, single-threaded (with \code{RAYON\_NUM\_THREADS=1} and \code{POLARS\_MAX\_THREADS=1} set in the environment), \code{cargo bench -p p2a-core --bench unified\_benchmarks} with the arguments \code{-- --data-dir <paper>/\allowbreak performance/\allowbreak comparisons/\allowbreak data}; copy the \code{rust\_unified\_*.json} it writes into \code{performance/\allowbreak comparisons/\allowbreak r\_comparison/\allowbreak results/}.
\item Merge, in \code{performance/\allowbreak comparisons/}: \code{./run\_unified.sh --merge-only}, which writes \code{comparison\_unified.csv}. Then set the two pinned memory files at the top of \code{generate\_paper\_figures.R} and \code{generate\_paper\_tables.R} (in \code{paper/\allowbreak code/}) to the new runs and regenerate the exhibits with \code{replicate.R}.
\end{enumerate}

\noindent The \proglang{R} script generates every dataset with seed~$= 42$ and writes it to CSV (153 files in the reported run), and the \proglang{Rust} harness reads the same files, so both languages estimate on identical data.
 Iteration counts are given in Appendix~\ref{app:benchmark-methodology}.

\subsection{Containerized reproduction}

The repository's \code{docker-compose.yml} provides a containerized deployment of the MCP server. For reproducing the paper's tables and figures, the native toolchain described above is recommended; a containerized paper build requires a multi-stage image with both \proglang{R} and \proglang{Rust}. The \code{Dockerfile} provided in \code{paper/\allowbreak Dockerfile.reproduce} builds the software with the \code{rust:1.89} image and runs the \proglang{R} pipeline on \code{rocker/r-ver:4.5.0} with OpenBLAS. Validation outputs should agree with the reported ones within the tolerances of Appendix~\ref{app:validation-tolerances}, but timings obtained in the container are not comparable to those reported here, because the container's \proglang{R} uses a newer version and an optimized BLAS (see Appendix~\ref{app:benchmark-methodology}). After building, run:

\begin{Code}
docker build -f paper/Dockerfile.reproduce -t p2a-paper .
docker run -v $(pwd)/paper:/output p2a-paper make all
\end{Code}

\noindent Results should match within the tolerances specified in Appendix~\ref{app:validation-tolerances}.

\section{Benchmark methodology} \label{app:benchmark-methodology}
\setcounter{table}{0} \setcounter{figure}{0}

This appendix provides complete details on the benchmark methodology used in Section~\ref*{sec:deployment}.

\subsection{Data generating processes}

Benchmark datasets are generated synthetically by the \proglang{R} benchmark script with a fixed random seed (seed $= 42$) and written to CSV files that the \proglang{Rust} harness reads, so both languages estimate on identical data (for a file it does not find, the harness falls back to its own generator and prints a warning). Most methods are run at $n \in \{100, 1{,}000, 10{,}000\}$; a few slow ones are capped at smaller sizes (spatial models, for instance, at $n = 1{,}024$).

For regression benchmarks, the $k = 5$ covariates are drawn independently as $x_{ji} \sim \mathcal{U}(-1, 1)$, and $y_i = \sum_{j=1}^{5} x_{ji} + u_i$ with $u_i \sim \mathcal{U}(0, 0.5)$. Panel data are balanced panels of $10 \times 10$, $50 \times 20$, and $100 \times 100$ entities by periods ($n = 100$, $1{,}000$, $10{,}000$), with $y_{it} = 0.1\, i + 0.5\, x_{1it} + 0.3\, x_{2it} + u_{it}$, where the entity effect $0.1\, i$ is linear in the entity index, $x_{1it}, x_{2it} \sim \mathcal{U}(-1, 1)$, and $u_{it} \sim \mathcal{U}(0, 0.5)$. For binary choice, $y_i = 1$ with probability $\Lambda(-1 + 0.5\, x_{1i} + 0.3\, x_{2i})$, where $\Lambda$ is the logistic function and $x_{1i}, x_{2i} \sim \mathcal{U}(-2, 2)$; logit and probit are fitted to the same data. Univariate time series combine a linear trend with a seasonal cycle of period 12, $y_t = 0.01\, t + 2 \sin(\pi t / 6) + u_t$ with $u_t \sim \mathcal{U}(0, 0.5)$, to which ARIMA$(1,1,1)$, STL, and MSTL are fitted; the bivariate series for VAR and Granger tests follow a VAR(1) with $\mathcal{N}(0, 0.5^2)$ innovations. The remaining method families (difference-in-differences, IV, RD, treatment effects, survival, count, ordered and multinomial outcomes, spatial models, GARCH, clustering, and factor analysis) have generators of the same kind.

The complete DGP specifications are the \code{generate\_*} functions of the \proglang{R} benchmark script, \code{performance/\allowbreak comparisons/\allowbreak r\_comparison/\allowbreak unified\_benchmark.R}. The survival data are censored at a rate of about 30\%, and the negative binomial and zero-inflated negative binomial models are fitted to overdispersed counts of their own.

Where the defaults of an \proglang{R} function would make it compute something other than the \pkg{p2a-core} call, the \proglang{R} side is configured so that both sides time the same estimator. The main departures from package defaults are these. ARIMA$(1,1,1)$ with drift is fitted by conditional sum of squares on both sides (\code{Arima(..., include.drift = TRUE, method = "CSS")}); STL uses a 13-point seasonal window; LOESS evaluates the direct surface (\code{surface = "direct"}); GLS fixes the AR(1) coefficient at 0.5 instead of estimating it; HAC standard errors use the Bartlett kernel with a rule-of-thumb lag and no prewhitening. Regression discontinuity is estimated at a fixed bandwidth $h = b = 0.3$ with HC1 variance, so the bandwidth selector is outside the comparison. Staggered difference-in-differences uses \pkg{did}'s outcome-regression estimator (\code{est\_method = "reg"}), a universal base period and analytic standard errors (no bootstrap). Double machine learning uses linear learners (\code{regr.lm}) and the same five folds on both sides; LTMLE uses influence-curve variance; t-SNE is exact (\code{theta = 0}) on both sides. Causal mediation is compared with the inverse-probability-weighting estimator that \pkg{p2a-core} implements, written in base \proglang{R}, not with \pkg{mediation}'s \fct{mediate}, which computes a different, simulation-based estimator. For the spatial methods, the weights matrix is the row-standardized 4-nearest-neighbor matrix (distance ties broken by the lower index), built outside the timed call on both sides; Moran's $I$ is tested under randomization, and the local Moran statistics use analytic moments (\code{conditional = FALSE}). The \proglang{R} random forest is not run at $n = 10{,}000$, and LOESS is timed over 10 iterations at that size.%

\subsection{Benchmark execution protocol}

Each benchmark configuration is timed over a fixed number of iterations:
\begin{itemize}
\item \proglang{R}: \fct{bench::mark} with 50 iterations by default and 20, 10, or 5 for slower methods (e.g., 20 for ARIMA); allocation is measured in the same call (\code{memory = TRUE}).
\item \proglang{Rust}: 10 untimed warm-up iterations followed by 100 timed iterations, or 3 and 20 for slow methods.
\end{itemize}

\noindent Both sides run on a single thread. The \proglang{Rust} phase runs with \code{RAYON\_NUM\_THREADS=1} and \code{POLARS\_MAX\_THREADS=1}, so the estimators that \pkg{rayon} would otherwise parallelize run sequentially; the \proglang{R} script sets \pkg{fixest} and \pkg{data.table} to one thread, and \proglang{R} uses the single-threaded reference BLAS.%

\proglang{R} benchmarks use the \pkg{bench} package, which records garbage collections during timing; iterations with a collection are kept (\code{filter\_gc = FALSE}). \proglang{Rust} benchmarks use a custom harness (\code{harness = false} in \code{Cargo.toml}; \code{crates/\allowbreak p2a-core/\allowbreak benches/\allowbreak unified\_benchmarks.rs}) with the warm-up phase above and no outlier removal. We report full timing distributions (minimum, quartiles, maximum, mean, standard deviation) rather than point estimates alone.

\subsection{Hardware and software environment}

All benchmarks run on identical hardware: an Intel Core~i7-9750H processor with 64~GB RAM running Linux, with \proglang{R} 4.3.3 linked against the reference BLAS/LAPACK of the operating system (\code{libblas3} 3.12.0) and \proglang{Rust} compiled with Cargo's optimized \code{bench} profile, without link-time optimization (see Appendix~\ref{app:reproducibility} for versions). The \pkg{faer} library (version~0.22) used by \pkg{p2a-core} does \emph{not} call an external BLAS; it implements its own GEMM microkernels in pure \proglang{Rust} with explicit SIMD via the \pkg{pulp} crate, dispatching at runtime to AVX2+FMA on x86-64 (or NEON on ARM). The two sides therefore differ in their linear algebra backends: \proglang{Rust} uses an optimized, SIMD-dispatched implementation, whereas \proglang{R} uses the unoptimized reference BLAS that a default Linux installation of \proglang{R} ships with. At the benchmark sizes this difference does not drive the reported ratios: for OLS at $n = 1{,}000$ with $k = 5$, forming $X^\top X$ and solving for the coefficients takes about 40~microseconds in \proglang{R} with the reference BLAS, under 1\% of the 5~milliseconds \proglang{R} needs for the benchmarked call, whose cost is dominated by formula handling, model-frame construction, and per-call overhead; the same holds for the panel, IV, and discrete-choice estimators. The choice of BLAS matters for methods dominated by large dense operations, such as GLS with an $n \times n$ covariance matrix, spatial models with $n \times n$ weight matrices, PCA on wide data, and the $n = 10{,}000$ runs of the benchmark suite; there, linking \proglang{R} against OpenBLAS, BLIS, or MKL would reduce \proglang{R}'s time and hence the ratio. The comparison is thus a realistic measure of what each ecosystem delivers in a default installation, not a controlled BLAS-versus-BLAS experiment.

\subsection{Per-method benchmark results}

Table~\ref{tab:benchmark-full} reports the per-method results for representative methods of each category at $n = 1{,}000$, the sample size of the summary in Section~\ref*{sec:deployment}. At that size \proglang{R} is the faster choice for 5 of the 129 methods compared: the Kalman filter, DBSCAN (the one in the table), PELT changepoint detection, PAM k-medoids and t-SNE.%

\begin{table}[htbp]
\centering
\renewcommand{\arraystretch}{1.15}
{\small\setlength{\tabcolsep}{4pt}
\begin{tabular}{llrrrrrr}
  \toprule
Category & Method & $n$ & R ($\mu$s) & Rust ($\mu$s) & Speedup & R mem. & Rust mem. \\
  \midrule
Causal & DiD & 1,000 & 3,174 & 120 & 26.5$\times$ & 905.9 KB & 207.4 KB \\
Causal & IV/2SLS & 1,000 & 2,251 & 133 & 17.0$\times$ & 496.5 KB & 241.7 KB \\
\midrule
Discrete & NegBin & 1,000 & 23,810 & 4,346 & 5.5$\times$ & 9.4 MB & 140.3 KB \\
Discrete & Logit & 1,000 & 1,790 & 388 & 4.6$\times$ & 1.8 MB & 165.7 KB \\
Discrete & Probit & 1,000 & 1,974 & 478 & 4.1$\times$ & 1.6 MB & 165.7 KB \\
\midrule
ML & K-Means ($k=3$) & 1,000 & 3,014 & 290 & 10.4$\times$ & 541.6 KB & 119.5 KB \\
ML & PCA & 1,000 & 258 & 44 & 5.9$\times$ & 238.1 KB & 75.0 KB \\
ML & DBSCAN & 1,000 & 5,658 & 10,783 & 0.5$\times$ & 6.4 KB & 31.6 MB \\
\midrule
Panel & RandomEffects & 1,000 & 13,493 & 209 & 64.4$\times$ & 3.6 MB & 374.5 KB \\
Panel & Hausman & 1,000 & 17,767 & 347 & 51.2$\times$ & 4.6 MB & 590.4 KB \\
Panel & FixedEffects & 1,000 & 4,374 & 135 & 32.4$\times$ & 1012.4 KB & 213.6 KB \\
Panel & HDFE (2-way) & 1,000 & 4,715 & 205 & 23.0$\times$ & 600.8 KB & 261.9 KB \\
\midrule
Regression & GLS & 1,000 & 9,347 & 36 & 258$\times$ & 38.9 MB & 128.4 KB \\
Regression & OLS & 1,000 & 3,228 & 148 & 21.8$\times$ & 1.0 MB & 168.4 KB \\
Regression & OLS + HC3 & 1,000 & 3,678 & 204 & 18.0$\times$ & 1.1 MB & 176.2 KB \\
Regression & LOESS & 1,000 & 19,784 & 2,596 & 7.6$\times$ & 292.8 KB & 89.6 KB \\
Regression & NLS & 1,000 & 1,413 & 675 & 2.1$\times$ & 1.2 MB & 399.5 KB \\
\midrule
Stats & ANOVA & 1,000 & 980 & 55 & 17.8$\times$ & 240.3 KB & 38.6 KB \\
Stats & $t$-test & 1,000 & 63 & 5 & 12.6$\times$ & 23.7 KB & 17 B \\
\midrule
Survival & Cox PH & 1,000 & 3,686 & 533 & 6.9$\times$ & 1.3 MB & 320.9 KB \\
Survival & Kaplan-Meier & 1,000 & 1,618 & 268 & 6.0$\times$ & 842.9 KB & 504.9 KB \\
\midrule
Time Series & MSTL & 1,000 & 1,661 & 354 & 4.7$\times$ & 810.0 KB & 108.1 KB \\
Time Series & ARIMA(1,1,1) & 1,000 & 4,382 & 2,017 & 2.2$\times$ & 3.7 MB & 128.6 KB \\
Time Series & STL & 1,000 & 428 & 338 & 1.3$\times$ & 186.7 KB & 86.4 KB \\
\midrule
Treatment & Matching & 1,000 & 26,852 & 825 & 32.6$\times$ & 12.9 MB & 572.2 KB \\
Treatment & IPW & 1,000 & 3,959 & 216 & 18.3$\times$ & 2.5 MB & 198.6 KB \\
   \bottomrule
\end{tabular}}
\caption{Performance benchmark results across representative methods (median execution time) at $n = 1{,}000$, the sample size of the speed summary in Section~\ref*{sec:deployment} and of the memory columns. Speedup = R time / Rust time. Memory columns show per-call allocation from R and Rust respectively.}
\label{tab:benchmark-full}
\end{table}

\subsection{Output agreement and excluded methods}

Each timed call also returns its main outputs (coefficients, standard errors, test statistics and the like), and the merge script \code{unified\_merge.R} compares the outputs of the two sides. This is an agreement check that decides which timings enter the exhibits; it is not the numerical validation of the methods, which Appendix~\ref{app:numerical-validation} describes. A (method, $n$) pair enters the speed and memory exhibits only if every compared output agrees within $\max(10^{-3}, 1\%$ of \proglang{R}'s value$)$ and both sides time the same computation; a few outputs are left out of the comparison for a stated reason (for instance the bootstrap standard errors, which come from different random number generators). Of the 368 pairs timed on both sides, 350 meet this rule, and at $n = 1{,}000$, 129 methods do; a further 36 (method, $n$) combinations ran on one side only and are not compared. Table~\ref{tab:benchmark-excluded} lists the 9 methods with at least one excluded pair and the reason. Four of them are excluded because the two sides do different amounts of work, although their outputs may agree; for the others the outputs differ. Where a default of \pkg{prompt2analytics} has changed to the reference package's own, the \proglang{R} call uses that default too: \pkg{Rtsne}'s defaults for t-SNE, cluster-robust standard errors with \pkg{etwfe} for extended TWFE, \pkg{did}'s varying base period and group-weighted overall effect for staggered difference-in-differences, and \pkg{changepoint}'s MBIC penalty for changepoint detection. The last three were aligned after the full run and timed again on the same machine; their entries replace those of the full run. The spatial tests (Moran's $I$ and local Moran) agree at $n = 100$ and $1{,}024$ and enter no $n = 1{,}000$ exhibit only because the spatial benchmarks run on square lattices of those sizes.%

\begin{table}[htbp]
\centering
{\footnotesize
\begin{tabular}{p{3.6cm}lp{7.6cm}}
\toprule
Method & $n$ excluded & Reason \\
\midrule
\multicolumn{3}{l}{\emph{The timed work differs}} \\
CTMLE & all & \pkg{ctmle} cross-validates the whole greedy search including the outcome-model updates; \pkg{p2a-core} keeps the outcome model fixed (the selected models also differ) \\
SAR, SEM, SAC & 100, 1,024 & \pkg{spatialreg} builds a dense $O(n^3)$ covariance matrix inside the call, which \pkg{p2a-core} does not; the standard errors also differ, the log-likelihoods only within the rule \\
\addlinespace
\multicolumn{3}{l}{\emph{The outputs differ}} \\
Panel unit root (LLC) & all & the Levin-Lin-Chu bias correction differs, so the statistic and $p$~value differ \\
Holt-Winters & 100, 10,000 & the optimizers stop at different smoothing parameters \\
Causal mediation & 100, 1,000 & the direct and indirect effects and the proportion mediated differ (the total effect agrees) \\
\addlinespace
\multicolumn{3}{l}{\emph{Excluded at $n = 100$ only (in the $n = 1{,}000$ exhibits)}} \\
Competing risks & 100 & the cumulative incidences agree, the standard error for the second cause differs from \fct{cuminc}'s \\
Random forest & 100 & the forests are grown from different random draws; the out-of-bag MSE differs by 5\% \\
\bottomrule
\end{tabular}}
\caption{Methods with benchmark pairs excluded from the speed and memory exhibits, and why. ``All'' is $n = 100$, $1{,}000$ and $10{,}000$; the spatial models run at $n = 100$ and $1{,}024$. Outputs are compared at $\max(10^{-3}, 1\%)$; the differences are those of \pkg{prompt2analytics}~0.7.1.}
\label{tab:benchmark-excluded}
\end{table}

\subsection{Per-method memory allocation}

\begin{figure}[htbp]
\centering
\IfFileExists{figures/benchmark_memory.pdf}{%
  \includegraphics[width=\textwidth]{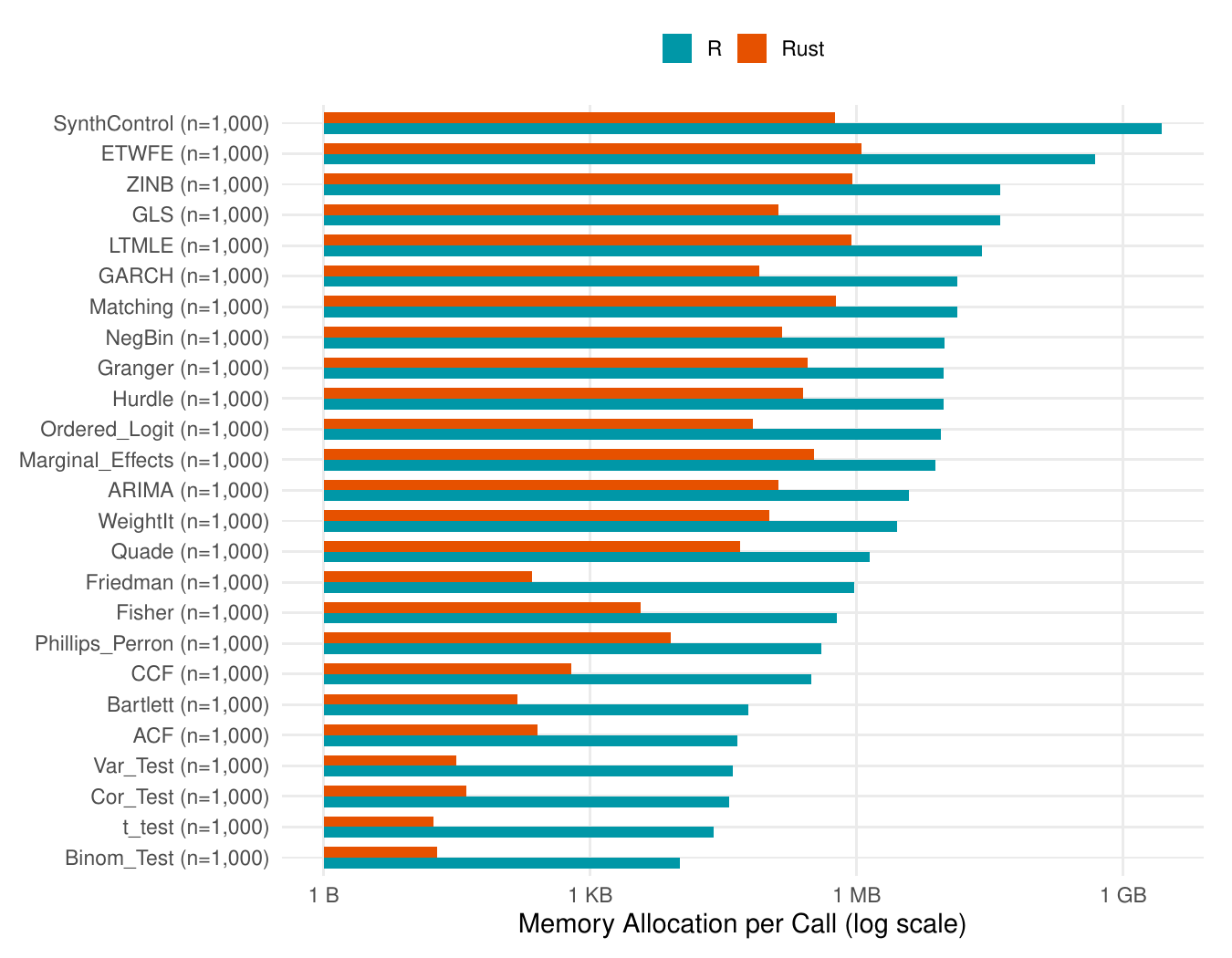}%
}{%
  \fbox{\parbox{\textwidth}{\centering\vspace{3cm}%
    [Figure: benchmark\_memory.pdf]\\%
    Generate with: \texttt{Rscript paper/code/generate\_paper\_figures.R}%
    \vspace{3cm}}}%
}
\caption{Memory allocation comparison between \proglang{R} and
\proglang{Rust} implementations for the 25 methods with the largest
\proglang{R}/\proglang{Rust} allocation ratios, ordered by absolute
\proglang{R} allocation. Among these 25, \proglang{Rust} allocates at
least twenty times less memory; most of them are hypothesis tests, discrete
choice and treatment effect methods.}
\label{fig:benchmark-memory}
\end{figure}

Figure~\ref{fig:benchmark-memory} compares per-call memory allocation between the \proglang{R} and \proglang{Rust} implementations for the 25 methods with the largest \proglang{R}/\proglang{Rust} allocation ratios, complementing the module-level summary in Section~\ref*{sec:deployment}.

\subsection{Validation tolerances} \label{app:validation-tolerances}

Numerical validation against \proglang{R} reference implementations uses sample-size-dependent tolerances. Every tolerance is relative, with a small absolute floor for values near zero: a comparison passes when $|\hat\theta_{\mathrm{Rust}} - \hat\theta_{\mathrm{R}}| \leq \varepsilon_{\mathrm{abs}} + \varepsilon_{\mathrm{rel}}\, |\hat\theta_{\mathrm{R}}|$. Table~\ref{tab:validation-tolerances} lists the tolerances by quantity and sample size.

\begin{table}[htbp]
\centering
{\small
\begin{tabular}{p{4.6cm}cccc}
\toprule
 & \multicolumn{3}{c}{$\varepsilon_{\mathrm{rel}}$} & \\
\cmidrule(lr){2-4}
Quantity & $n < 100$ & $100 \leq n \leq 1{,}000$ & $n > 1{,}000$ & $\varepsilon_{\mathrm{abs}}$ \\
\midrule
Coefficients & $10^{-6}$ & $10^{-8}$ & $10^{-10}$ & $10^{-12}$ \\
Standard errors & $10^{-5}$ & $10^{-6}$ & $10^{-8}$ & $10^{-14}$ \\
Test statistics, $R^2$, $F$, $\chi^2$, log-likelihood, information criteria, variance components, CI bounds & $10^{-5}$ & $10^{-6}$ & $10^{-8}$ & $10^{-14}$ \\
$p$-values & $10^{-5}$ & $10^{-6}$ & $10^{-8}$ & $10^{-12}$ \\
Iterative estimators (alternating projections, MLE) & \multicolumn{3}{c}{stated in each test} & $10^{-12}$ \\
CLI output printed with $d$ decimals & \multicolumn{3}{c}{0} & $0.5 \times 10^{-d}$ \\
Counts and degrees of freedom & \multicolumn{3}{c}{exact} & \\
\bottomrule
\end{tabular}}
\caption{Validation tolerances by quantity and sample size, as implemented by the validation harness (\code{p2a\_validation::Tol}). A comparison passes when $|\hat\theta_{\mathrm{Rust}} - \hat\theta_{\mathrm{R}}| \leq \varepsilon_{\mathrm{abs}} + \varepsilon_{\mathrm{rel}}\, |\hat\theta_{\mathrm{R}}|$.}
\label{tab:validation-tolerances}
\end{table}

Looser tolerances for small samples reflect increased sensitivity to algorithmic differences when matrices are ill-conditioned. Iterative estimators stop at convergence criteria that differ between implementations, so their tests state a tolerance and the reason for it; where possible, the reference case refines \proglang{R}'s estimate to the exact optimum (the ordered, count and multinomial models, for instance), so that the tolerance can stay small.%

Edge cases (singular matrices, near-separation in logit/probit, small cluster counts) are tested separately with method-specific tolerances documented in the test code. At tag \code{v0.7.1} all validation tests pass: the status page generated from a full run (\code{validation/\allowbreak VALIDATION\_STATUS.md}) lists 1{,}632 \code{test\_validate\_*} tests passed and none failed, 1{,}274 of them in \pkg{p2a-core} and 358 in \pkg{p2a-cli} (138) and \pkg{p2a-mcp} (220).%


\section[Numerical validation against R]{Numerical validation against \proglang{R}} \label{app:numerical-validation}
\setcounter{table}{0} \setcounter{figure}{0}

Following established practice for assessing the numerical reliability of statistical software~\citep{McCullough:1998, McCullough+Vinod:1999}, we validate methods against reference \proglang{R} implementations wherever an established reference exists, using sample-size-dependent tolerances (looser for small samples where ill-conditioning amplifies differences, tighter for large samples). Reference packages include \fct{lm}/\pkg{sandwich} for OLS, \pkg{plm}/\pkg{fixest} for panel data, \fct{glm}, \pkg{MASS}, \pkg{pscl}, \pkg{nnet} and \pkg{mlogit} for discrete choice, \pkg{AER} for instrumental variables, \pkg{rdrobust} for regression discontinuity, \pkg{survival} for survival analysis, \pkg{forecast} and \pkg{lmtest} for time series, and \proglang{R}'s \pkg{stats} for hypothesis tests.
 All validation tests use fixed random seeds (seed $= 42$) for reproducibility; reference \proglang{R} scripts are provided in the supplementary materials.

The Longley dataset~\citep{Longley:1967}, with its extreme multicollinearity (condition number $> 10^9$), provides a stringent test. Table~\ref{tab:validation-ols} shows coefficients match \proglang{R}'s \fct{lm} to about 14 significant digits (largest relative difference $6.4 \times 10^{-15}$): a design this ill-conditioned is not solved through the normal equations but by the same pivoted QR decomposition that \fct{lm} uses.%

\begin{table}[htbp]
\centering
\renewcommand{\arraystretch}{1.15}
\begin{tabular}{lrrr}
\toprule
Coefficient & \proglang{R} \fct{lm} & \pkg{prompt2analytics} & Rel.\ difference \\
\midrule
(Intercept) & $-3482.259$ & $-3482.259$ & $7.8 \times 10^{-16}$ \\
GNP.deflator & $0.01506$ & $0.01506$ & $5.6 \times 10^{-15}$ \\
GNP & $-0.03582$ & $-0.03582$ & $2.9 \times 10^{-15}$ \\
Unemployed & $-0.02020$ & $-0.02020$ & $5.2 \times 10^{-16}$ \\
Armed.Forces & $-0.01033$ & $-0.01033$ & $8.4 \times 10^{-16}$ \\
Population & $-0.05110$ & $-0.05110$ & $6.4 \times 10^{-15}$ \\
Year & $1.82915$ & $1.82915$ & $8.5 \times 10^{-16}$ \\
\midrule
$R^2$ & $0.9955$ & $0.9955$ & $< 10^{-15}$ \\
\bottomrule
\end{tabular}
\caption{OLS validation: Longley dataset ($n = 16$, $k = 6$). The Longley
dataset's extreme multicollinearity (condition number $> 10^9$) provides a
stringent near-singular test case: the design matrix is close to
rank-deficient, so the fit takes the pivoted QR decomposition (as \fct{lm}
does) rather than the normal equations. All coefficients match to about 14
significant digits (largest relative difference $6.4 \times 10^{-15}$).}
\label{tab:validation-ols}
\end{table}

Robust standard errors (HC0--HC3) match \pkg{sandwich}~\citep{Zeileis:2004} to $< 10^{-7}$; panel fixed effects match \pkg{plm}~\citep{Croissant+Millo:2008} to $< 10^{-6}$ on the Grunfeld dataset; two-way HDFE via the MAP algorithm~\citep{Gaure:2013} matches \pkg{fixest}'s \fct{feols}~\citep{Berge+etal:2026} to $< 10^{-6}$.

Beyond the methods shown above, the validation suite spans all ten method categories with more than 5,100 individual test cases (1,277 specifically targeting validation against \proglang{R} reference implementations or known data-generating processes). Statistical tests ($t$~tests, one- and two-way ANOVA, chi-squared, Fisher's exact, Shapiro-Wilk) are validated against \proglang{R}'s \pkg{stats} package; so are the Wilcoxon and Kolmogorov-Smirnov tests: the statistics ($W$ and $V$; $D$) and the exact and asymptotic $p$~values match \fct{wilcox.test} and \fct{ks.test}, with the exact distribution chosen by \proglang{R}'s rules. Logit and probit match \fct{glm} coefficients and standard errors; ordered logit and probit (\pkg{MASS}'s \fct{polr}), negative binomial (\fct{glm.nb}), zero-inflated Poisson and negative binomial (\pkg{pscl}), multinomial logit (\pkg{nnet}), and conditional and mixed logit (\pkg{mlogit}) are validated against those packages. For time series, ARIMA's conditional-sum-of-squares fit matches \pkg{forecast}'s \fct{Arima} with \code{method = "CSS"} and its forecasts match \fct{predict.Arima}, and the Granger causality test matches \pkg{lmtest}'s \fct{grangertest}; VAR estimates and impulse responses match \pkg{vars}' \fct{VAR} and \fct{irf}. The \pkg{p2a-core} test suite comprises 5{,}180 test functions, of which 1{,}277 are validation tests that compare output against \proglang{R} reference implementations or known data-generating processes (Table~\ref{tab:test-distribution}).  Every category in Table~\ref{tab:test-distribution} has at least 61 tests, and the individual modules behind the most intricate methods (panel, matching, TMLE, HDFE) have 33--134 each.
 Continuous integration (GitHub Actions) runs on every push to \code{main} and on pull requests targeting it: format checks; the unit and integration test suites of \pkg{p2a-core}, \pkg{p2a-mcp} (with its HTTP, LLM, authentication, and WebSocket features), and \pkg{p2a-cli}, which include documentation tests that run every documented command-line example and MCP tool example and check the generated references; the tests of the small text-helper and terminal-client crates; the documentation examples of \pkg{p2a-core} and \pkg{p2a-mcp}; the tests of the validation harness \pkg{p2a-validation}, which parse every committed \proglang{R} reference case and include two source guards against missing-value-unaware column reads and unsafe numerical patterns (comparing floating-point numbers without a total order, computing upper tails as one minus a distribution function, literal critical values); a strict lint of the validation registry against the reference cases and the test names; and a check that the generated validation status page reports the current number of validation tests. To stay within the hosted runner's time and memory budget it builds a reduced feature set, and a separate step fails if that feature set pulls in the DuckDB backend (the DuckDB backend, the conversation database, GPU dispatch, and the desktop frontend are exercised locally before releases), and \code{clippy} runs for reporting without gating merges.
 Line-level code coverage is not currently tracked as a CI gate; running \code{cargo-tarpaulin} (LLVM engine) over the library tests and the five validation test binaries of \pkg{p2a-core} (CI feature set; the two benchmark test binaries are left out) yields 89.4\% line coverage for \pkg{p2a-core} (86{,}589 of 96{,}832 lines),
 reflecting the large number of edge-case code paths (error handling, fallback solvers, GPU dispatch stubs) that are exercised only under specific hardware or data conditions.  We consider validation breadth (1{,}632 validation tests spanning all method categories, 1{,}458 of them against \proglang{R} reference cases) a more informative quality signal than aggregate line coverage for a numerical library.  The CI pipeline does \emph{not} execute the \proglang{R} reference scripts; cross-language validation is run manually before releases and the reference outputs are checked into the repository.  All Rust-side validation tests can be run via \code{cargo test} on \pkg{p2a-core}, \pkg{p2a-cli}, and \pkg{p2a-mcp}.

In Table~\ref{tab:test-distribution}, tests are \code{\#[test]}-annotated functions under \code{crates/p2a-core/src/} and \code{crates/p2a-core/tests/} at tag \code{v0.7.1} (the benchmark harness is excluded). Validation tests are those that compare against \proglang{R} reference implementations or verify recovery of known parameters from simulated data-generating processes; operationally, they are the functions whose name begins with \code{test\_validate\_}, a naming convention rather than an exhaustive census of cross-language comparisons (three of the 1{,}277 are read-only SQL guards of the database module that the convention sweeps in, and the 358 validation tests of \pkg{p2a-cli} and \pkg{p2a-mcp}, which check the CLI exhibits and MCP handlers against the same \proglang{R} reference cases, are not counted). Three asynchronous validation tests of the statistical tests are counted under Validation but not under Tests, which counts \code{\#[test]} functions only.
 Methods are counted as defined in Section~\ref*{sec:tools}: distinct procedures reachable as MCP tools, excluding alternative variance estimators, tuning selectors, post-estimation companions and numerical utilities; a further 54 methods are reachable only from the \proglang{Rust} API and are not counted. Rows follow the source module a test lives in. The last row is a residual: alongside data, simulation, export and visualization it holds linear-algebra, error-handling, memory and resource-limit, identification-diagnostics and integration-directory tests, so 514 of its 714 tests are data, simulation, export or visualization proper.%

\paragraph{Monte Carlo validation of statistical properties.}
Point-estimate matching against \proglang{R} verifies that the same numbers are produced, but does not test whether confidence intervals, standard errors, and $p$-values have correct statistical properties. A separate Monte Carlo validation framework (\code{paper/code/mc\_validation/}) addresses this by running repeated simulations under known data-generating processes and checking five properties: (i)~95\% confidence interval coverage rates, (ii)~standard error calibration (ratio of mean reported SE to empirical SD of estimates), (iii)~Type~I error rates at $\alpha = 0.05$, (iv)~negative controls confirming that standard SEs \emph{fail} under heteroskedasticity, and (v)~statistical power under the alternative. Tolerances are derived from binomial confidence intervals around the nominal rates, accounting for finite-simulation variability.

Across 22 methods (OLS with classical and HC0--HC3 standard errors, panel FE/RE, logit, probit, IV/2SLS, DiD, IPW, TMLE, and nine hypothesis tests), evaluated as 30 estimator--parameter combinations over 98 test scenarios at sample sizes $n \in \{200, 1{,}000\}$ with 2{,}000 Monte Carlo replications each, 95 pass (96.9\%).
  Two additional negative-control scenarios (standard OLS SEs applied to heteroskedastic data) correctly detect under-coverage, confirming that robust SEs are needed.  All 34 SE accuracy tests pass (mean ratio 0.999), and 17 of the 18 Type~I error tests pass. The exception is the two-sample Kolmogorov-Smirnov test at $n = 200$ (100 observations per sample), which rejects in 3.7\% of the replications, below the tolerance band: with 100 observations per sample the statistic moves in steps of $1/100$, and the test is conservative, as \proglang{R}'s \fct{ks.test} is in the same design (3.75\% in 4{,}000 replications).  Mean confidence interval coverage is 0.951 (nominal 0.950).  The two coverage failures are marginal over-coverage at $n = 1{,}000$ (OLS 96.0\%, logit 96.3\%), exceeding the nominal rate by 1.0 and 1.3 percentage points respectively.  IPW uses the efficient influence function variance estimator of \citet{Lunceford2004}, which accounts for propensity score estimation uncertainty, achieving 94.7\% coverage at $n = 200$ and 95.1\% at $n = 1{,}000$ (SE ratio $\approx 1.0$).  The simulation code and the full results of the run reported here (\code{paper/code/mc\_validation/results/mc\_validation\_20261119\_222437.json}) are included in the supplementary materials.

\begin{table}[htbp]
\centering
{\small
\begin{tabular}{lrrr}
\toprule
Module & Tests & Validation & Methods \\
\midrule
Regression (OLS, diagnostics, NLS, LOESS, GLS) & 434 & 134 & 15 \\
Panel data (FE, RE, HDFE, GMM) & 289 & 97 & 8 \\
Causal inference (DiD, IV, RD, synth) & 387 & 84 & 14 \\
Treatment effects (IPW, TMLE, DML, matching) & 606 & 149 & 17 \\
Discrete choice (logit, probit, count) & 216 & 80 & 10 \\
Time series (VAR, ARIMA, GARCH, Kalman) & 391 & 101 & 17 \\
Statistical tests & 845 & 260 & 32 \\
ML (clustering, PCA, t-SNE, SVM) & 990 & 181 & 16 \\
Spatial econometrics & 247 & 56 & 9 \\
Survival analysis & 61 & 34 & 5 \\
Data, simulation, export, visualization, other & 714 & 101 & --- \\
\midrule
\textbf{Total} & \textbf{5{,}180} & \textbf{1{,}277} & \textbf{143} \\
\bottomrule
\end{tabular}}
\caption{Test distribution by module category.}
\label{tab:test-distribution}
\end{table}

For complex causal inference and treatment effect methods, validation depth varies. IV/2SLS is validated against \pkg{AER}'s \fct{ivreg}: coefficients, classical and HC1 standard errors, and the first-stage partial $F$ of the excluded instruments. Sharp and fuzzy regression discontinuity are validated against \pkg{rdrobust}~\citep{Calonico+etal:2014, rdrobust} at given bandwidths $h$ and $b$: conventional and bias-corrected estimates, conventional and robust standard errors, and confidence intervals. The automatic bandwidths are \pkg{p2a-core}'s own and differ from \pkg{rdrobust}'s, so a call without $h$ and $b$ does not reproduce \pkg{rdrobust}. Staggered difference-in-differences~\citep{Callaway+SantAnna:2021} is validated against the formulas of the \pkg{did} package (outcome-regression estimator without covariates, universal base period, analytic standard errors, written out in \proglang{R}): the group-time effects, the simple, group and event-study aggregates, and the joint pre-trend test, except the overall summary of the group aggregation, which differs. For causal mediation, the reference is an inverse-probability-weighting estimate written in base \proglang{R} with the same trimming rule, not the \pkg{mediation} package; the total effect and the rows used match, while the direct and indirect effects are a recorded difference. Canonical 2$\times$2 difference-in-differences, IPW and doubly robust estimation (AIPW) are checked on synthetic datasets with known treatment effects (e.g., true ATT~$=5$ for DiD, true ATE~$=0.75$ for IPW/AIPW) rather than against an \proglang{R} reference case; for IPW, only the refusal of missing treatment or covariate values is compared with \proglang{R}. Propensity score matching is validated against \pkg{MatchIt}~\citep{Ho+etal:2011} for balance diagnostics (standardized mean differences).  FEGLM is validated against \pkg{alpaca}'s \fct{feglm}~\citep{alpaca}, with \pkg{fixest}'s \fct{feglm}~\citep{Berge+etal:2026} as a secondary reference, for coefficient sign, pseudo~$R^2$, and the logit/probit scaling ratio~($\approx 1.6$).  TMLE has nine validation tests that verify the targeting step, clever covariate formula, influence curve properties, propensity score truncation, counterfactual predictions on simulated data, and the refusal of missing values; these check mathematical identities and DGP-implied ranges rather than exact \proglang{R} output values. In total, 44 \proglang{R} validation scripts with 96 expected-value CSVs, and the \proglang{R} reference harness (\code{validation/r/}, 129 scripts) with its 405 reference cases (\code{validation/expected/*.json}), are provided in the supplementary materials.%

Several complex methods---extended TWFE, Goodman-Bacon decomposition, Double/\allowbreak Debiased ML, synthetic control, SCPI, CTMLE, LTMLE, CBPS, and entropy balancing---are pinned to \proglang{R} reference cases as well as checked with DGP-based tests. Extended TWFE is compared with \pkg{etwfe}, the Goodman-Bacon decomposition with \pkg{bacondecomp}, SCPI with \pkg{scpi}, CBPS with \pkg{CBPS}, entropy balancing with \pkg{WeightIt}, and LTMLE with \pkg{ltmle}. Where a package's default tuning parameters, cross-validation splits or optimizers would make an exact comparison depend on those choices, the reference is the estimator itself written out in \proglang{R}: the published Double/\allowbreak Debiased ML scores with fixed folds, the synthetic-control weight problem solved with \pkg{quadprog}, and the CTMLE selection criteria. Some quantities of extended TWFE, synthetic control, SCPI and CBPS are recorded deviations. The DGP-based tests generate data from a known process (e.g., true ATT~$=5$, true coefficient~$=1$) and verify that the estimator recovers the parameter within tolerance, that pre-trends are null when they should be, that weights sum correctly, and that confidence intervals have appropriate coverage.%

Appendix~\ref{app:validation-tolerances} documents tolerance thresholds by quantity and sample size. Appendix~\ref{app:implementation} lists known differences from reference implementations (default robust SE type, convergence tolerances, $R^2$ variant selection)---none affecting the validity of statistical inference.

For core panel methods, \pkg{prompt2analytics} provides comparable coverage to specialized \proglang{R} packages; the primary remaining gap is Conley spatial standard errors. Users requiring maximum performance for high-dimensional fixed effects should note that \pkg{fixest}~\citep{Berge+etal:2026} likely outperforms \pkg{prompt2analytics} due to its highly optimized \proglang{C++} implementation. The distinguishing features are the natural language interface and fully local execution without \proglang{R} dependencies; the package complements rather than replaces specialized tools.

\section{Implementation notes} \label{app:implementation}
\setcounter{table}{0} \setcounter{figure}{0}

This appendix documents implementation caveats and limitations for specific methods.

\subsection{Instrumental variables}

The two-stage least squares (2SLS) implementation reports first-stage $F$-statistics for instrument relevance: the partial $F$ of the excluded instruments (with robust standard errors, its HC1 Wald form), as \pkg{AER}'s diagnostics do.
 The traditional rule of thumb ($F > 10$) from \citet{Staiger+Stock:1997} has been superseded by more nuanced guidance. \citet{Stock+Yogo:2005} provide critical values depending on the number of instruments and acceptable bias levels; \citet{Lee+etal:2022} offer further refinements for inference under weak identification. The current implementation does not provide Stock-Yogo critical values or weak-identification-robust inference methods (Anderson-Rubin, conditional likelihood ratio). Users with potentially weak instruments should verify results using \proglang{R}'s \pkg{ivmodel} or \pkg{AER} packages.

\subsection{Difference-in-differences}

The difference-in-differences (DiD) implementation assumes the canonical two-group, two-period design. Recent econometric literature has documented severe biases when this estimator is applied to staggered treatment timing. \citet{Goodman-Bacon:2021} demonstrates that two-way fixed effects DiD produces a weighted average of all possible $2 \times 2$ comparisons, including problematic ``forbidden'' comparisons using already-treated units as controls. \citet{deChaisemartin+DHaultfoeuille:2020} and \citet{Sun+Abraham:2021} propose alternative estimators robust to treatment effect heterogeneity.

\pkg{prompt2analytics} implements staggered DiD via Callaway-Sant'Anna \citep{Callaway+SantAnna:2021}, Goodman-Bacon decomposition, and extended two-way fixed effects (TWFE) \citep{Wooldridge:2025}. Users with complex staggered designs may also consult \pkg{fixest}'s \fct{sunab} function or the \pkg{did} package in \proglang{R} for additional diagnostics.

\subsection{Random effects}

The random effects estimator uses the Swamy-Arora variance component estimator, which can produce negative variance estimates for $\sigma^2_\alpha$ (the between-entity variance) in certain data configurations. When this occurs, the implementation truncates the estimate to zero and proceeds with pooled OLS, issuing a warning.

\subsection{Discrete choice models}

Logit and probit models report coefficients on the latent index scale. For interpretation, marginal effects are computed as \emph{Average Marginal Effects} (AME): the partial derivative $\partial \Pr(y=1)/\partial x_j$ is evaluated at each observation's covariate values, then averaged across the sample. This differs from \emph{Marginal Effects at Means} (MEM), which evaluates derivatives at the sample mean of all covariates. AME is generally preferred because it does not depend on potentially unrepresentative ``average'' covariate values~\citep{Cameron+Trivedi:2005}.

\subsection{Time series models}

Autoregressive integrated moving average (ARIMA) estimation supports non-seasonal models only: ARIMA$(p,d,q)$ with orders given by the user (there is no automatic order selection), fitted by exact conditional sum of squares (CSS), with an optional mean and, for $d \leq 1$, an optional drift. Seasonal ARIMA (SARIMA) is not implemented; seasonal series can be decomposed with STL or MSTL.%

Vector autoregression (VAR) and vector error correction model (VECM) implementations support lag selection via AIC/BIC and Johansen cointegration testing, but do not implement structural VAR identification.

\subsection{Regression diagnostics validation}

Diagnostic tests are validated against their \proglang{R} reference implementations: Jarque-Bera normality test statistics match \pkg{tseries}~\citep{tseries} to $< 10^{-4}$, Breusch-Pagan heteroskedasticity tests and Durbin-Watson autocorrelation statistics match \pkg{lmtest}~\citep{lmtest} to $< 10^{-4}$ and $< 10^{-6}$ respectively, and variance inflation factors (VIF) match \pkg{car}~\citep{car} to $< 10^{-6}$.

\subsection{Known differences from reference implementations}
\label{app:known-differences}

A small number of intentional differences exist between \pkg{prompt2analytics} and reference implementations. First, \pkg{prompt2analytics} defaults to HC1 robust standard errors (consistent with \proglang{Stata}'s \code{robust} option), while \proglang{R}'s \pkg{sandwich} defaults to HC3. Second, \proglang{R} uses variable names in output; \pkg{prompt2analytics} uses numeric indices internally but displays names in formatted output. Third, for panel models we report ``within $R^2$'' by default, matching \pkg{plm}'s convention for fixed effects models. Fourth, iterative methods (HDFE, maximum likelihood estimation) use a default convergence tolerance of $10^{-8}$, which may differ slightly from \proglang{R} package defaults. These differences are documented in the method documentation and do not affect the validity of statistical inference.

\noindent Coverage gaps and unimplemented methods are documented in Appendix~\ref{app:best-practices} (Table~\ref{tab:method-coverage}).

\section{Extended examples} \label{app:extended-examples}
\setcounter{table}{0} \setcounter{figure}{0}

This appendix collects additional examples that complement the core demonstrations in Section~\ref*{sec:examples}.

\subsection{Command-line interface} \label{app:cli-examples}

The command-line interface provides programmatic access for scripted workflows.\footnote{The output shown here is that of version 0.7.1, as fixed by the CLI's golden-output tests (\code{crates/\allowbreak p2a-cli/\allowbreak tests/\allowbreak golden/}, whose numbers are checked against \proglang{R}). The full session, captured with version 0.7.1, is in \code{paper/\allowbreak transcripts/\allowbreak section4\_2\_cli\_output.txt}.} Commands follow a hierarchical structure with sessions maintaining state across invocations:

\begin{Sinput}
$ p2a --session analysis.json data load grunfeld.csv --name grunfeld
\end{Sinput}

\begin{Soutput}
Dataset: grunfeld
  Rows: 200
  Columns: 5
  Column names: firm, year, inv, value, capital
\end{Soutput}

\begin{Sinput}
$ p2a --session analysis.json reg ols grunfeld \
    -y inv -x value capital --robust hc1
\end{Sinput}

\begin{Soutput}
OLS Regression Results
============================================================
Variable         Coefficient   Std. Error    t-value    p-value
------------------------------------------------------------
(Intercept)       -42.714369    11.574701     -3.690     0.0003***
value               0.115562     0.006811     16.967     0.0000***
capital             0.230678     0.048866      4.721     0.0000***
------------------------------------------------------------
R-squared: 0.812408
Adj. R-squared: 0.810504
Observations: 200
Standard errors: HC1 (heteroskedasticity-robust)
\end{Soutput}

\begin{Sinput}
$ p2a --session analysis.json panel fe grunfeld \
    -y inv -x value capital --entity firm
\end{Sinput}

\begin{Soutput}
Fixed Effects (Within) Estimation Results
============================================================
Variable         Coefficient   Std. Error    t-value    p-value
------------------------------------------------------------
value               0.110124     0.011857      9.288     0.0000***
capital             0.310065     0.017355     17.867     0.0000***
------------------------------------------------------------
R-squared (within): 0.766758,  Observations: 200,  Groups: 10
Standard errors: classical
F-statistic: 309.0142 (p-value: 0.0000)
\end{Soutput}

\noindent The session mechanism records all commands and can export them as an executable shell script for exact reproduction.

\subsection[Comparison with R]{Comparison with \proglang{R}}

For reference, the equivalent \proglang{R} code for the fixed effects estimation shown in Section~\ref*{sec:examples-chat} is:

\begin{Sinput}
library("plm")
data("Grunfeld", package = "plm")
fe_model <- plm(inv ~ value + capital, data = Grunfeld,
                index = c("firm", "year"), model = "within")
summary(fe_model)
\end{Sinput}

\begin{Soutput}
Oneway (individual) effect Within Model

Call:
plm(formula = inv ~ value + capital, data = Grunfeld, model = "within",
    index = c("firm", "year"))

Balanced Panel: n = 10, T = 20, N = 200

Residuals:
      Min.    1st Qu.     Median    3rd Qu.       Max.
-184.00857  -17.64316    0.56337   19.19222  250.70974

Coefficients:
        Estimate Std. Error t-value  Pr(>|t|)
value   0.110124   0.011857  9.2879 < 2.2e-16 ***
capital 0.310065   0.017355 17.8666 < 2.2e-16 ***
---
Signif. codes:  0 '***' 0.001 '**' 0.01 '*' 0.05 '.' 0.1 ' ' 1

Total Sum of Squares:    2244400
Residual Sum of Squares: 523480
R-Squared:      0.76676
Adj. R-Squared: 0.75311
F-statistic: 309.014 on 2 and 188 DF, p-value: < 2.22e-16
\end{Soutput}

The \pkg{prompt2analytics} implementation produces numerically equivalent results---identical coefficients (0.110124, 0.310065), standard errors, and $R^2$ to the output shown in Section~\ref*{sec:examples-chat} (see also Section~\ref*{sec:evaluation})---while offering a conversational interface for users unfamiliar with \proglang{R} syntax.

\subsection{Time series analysis}

The basic time series workflow (stationarity testing and ARIMA fitting) is demonstrated in Section~\ref*{sec:examples-ts}. Here we note a limitation: order selection is delegated to the LLM rather than algorithmic search, so it is not equivalent to \proglang{R}'s \code{auto.arima()}~\citep{Hyndman+Khandakar:2008}.

\subsection{Handling messy data}

Real-world datasets often require cleaning before analysis. The system detects non-standard missing indicators and guides type conversion:

\begin{Sinput}
User: Load survey_responses.csv and describe the data.
\end{Sinput}

\begin{Soutput}
Dataset: survey_responses (2,847 rows x 6 columns)
Note: 'income' and 'satisfaction' are typed as String, likely due to
non-standard missing value indicators (".", "N/A").
\end{Soutput}

\begin{Sinput}
User: Replace "." and "N/A" with proper missing values, then convert
      income and satisfaction to numeric.
\end{Sinput}

\begin{Soutput}
Cleaned: 89 values replaced across 2 columns.
  income:        now Float64, 52 missing (1.8%)
  satisfaction:  now Float64, 37 missing (1.3%)
\end{Soutput}

\noindent The next example demonstrates a common challenge: ambiguous column names that do not match natural language descriptions. The dataset uses coded variable names rather than descriptive labels.

\begin{Sinput}
User: Load hr_extract_q3.csv and describe the data.
\end{Sinput}

\begin{Soutput}
Dataset: hr_extract_q3 (1,204 rows x 8 columns)
  emp_id:    Int64 (1204 unique)
  dept_cd:   String (12 unique: "ENG", "MKT", "FIN", ...)
  var_03:    Float64 (range: 28000-185000)
  var_04:    Float64 (range: 0.5-35.2)
  var_05:    Int64 (0 or 1)
  q3_rating: Float64 (range: 1.0-5.0, 23 missing)
  loc_cd:    String (8 unique: "NYC", "SFO", "CHI", ...)
  dte_hire:  String (formats vary: "2015-03-12", "03/12/2015")
\end{Soutput}

\begin{Sinput}
User: var_03 is salary and var_04 is years of experience.
      Regress salary on experience and department with robust SEs.
\end{Sinput}

\begin{Soutput}
Renamed: var_03 -> salary, var_04 -> experience
Note: dept_cd is categorical (12 levels); using treatment coding
with reference category "ENG".

OLS Regression (HC1 robust standard errors)
  Dependent variable: salary
  Observations: 1,204
  ...
\end{Soutput}

\noindent This example illustrates both a strength and a limitation. The system correctly maps user-provided variable descriptions to coded column names and handles the categorical department variable automatically. However, the user must know what the coded variables represent---the system cannot infer that \code{var\_03} is salary from its range alone.  Inconsistent date formats in \code{dte\_hire} (ISO~8601 and US~format in the same column) would require explicit cleaning before use as a time variable.


\section{End-to-end evaluation protocol} \label{app:e2e-eval}
\setcounter{table}{0} \setcounter{figure}{0}

This appendix provides full protocol details for the end-to-end evaluation reported in Section~\ref*{sec:evaluation}.  The automated evaluation harness drives the live \pkg{prompt2analytics} HTTP backend, loading datasets, sending prompts at varying clarity levels, and scoring complete responses including tool calls and LLM interpretations.  Complete prompts and scoring data are provided in the supplementary materials.  The single-turn evaluation was run with \pkg{prompt2analytics}~0.7.2 (tag \code{v0.7.2}, commit \code{1cf0923}) on 20~November~2026, against a release build of the HTTP backend on the local machine; because the harness opens a new session for each prompt and runs the models in parallel, the backend was started with \code{P2A\_MAX\_SESSIONS=2000} (the default of 100 live sessions would refuse new sessions part-way through). The Chrome multi-turn evaluation (Section~\ref{app:e2e-chrome} below) was run with the same version on 5~December~2026; Section~\ref*{sec:evaluation} notes how version 0.7.2 differs from version 0.7.1.%

\subsection{Models}

Table~\ref{tab:e2e-models} lists the six models evaluated, spanning frontier cloud, efficient cloud, and open-source deployment scenarios.

\begin{table}[htbp]
\centering
{\small
\begin{tabular}{llll}
\toprule
Model & Provider & Purpose & Parameters \\
\midrule
GPT-4.1 Mini      & OpenRouter (OpenAI) & Frontier cloud   & undisclosed \\
Claude Sonnet 4.6 & OpenRouter (Anthropic) & Balanced cloud & undisclosed \\
Claude Haiku 4.5  & OpenRouter (Anthropic) & Fast cloud     & undisclosed \\
Gemini 2.5 Flash  & OpenRouter (Google) & Fast cloud        & undisclosed \\
Ministral 3B      & OpenRouter    & Minimal open-source    & 3B \\
Llama 4 Scout     & OpenRouter (Meta) & Open-source MoE    & 17B active (109B total) \\
\bottomrule
\end{tabular}}
\caption{Models evaluated in end-to-end testing. All models accessed through
OpenRouter at temperature~$=0$ (the Claude models through its OpenAI-compatible
interface; in the version 0.1.0 run they were accessed through the Anthropic API). Open-source models (Ministral~3B, Llama~4~Scout)
can alternatively be served locally via Ollama. Tool definitions
auto-generated from MCP router schemas (119~Tier-1 tools).}
\label{tab:e2e-models}
\end{table}

\subsection{Synthetic datasets}

Six datasets with known data-generating processes provide ground-truth parameters for scoring. Table~\ref{tab:e2e-datasets} summarizes each dataset.

\begin{table}[htbp]
\centering
{\small
\begin{tabularx}{\textwidth}{l l r >{\raggedright\arraybackslash}X}
\toprule
Dataset & Type & $n$ & Key DGP features \\
\midrule
\code{eval\_cross\_section} & Cross-section & 500 &
  Salary linear in \code{edu}, \code{exp}, and \code{edu}${\times}$\code{exp}; intercept 25000; $\beta_{\text{edu}}{=}3000$, $\beta_{\text{exp}}{=}1500$, $\beta_{\text{int}}{=}500$ \\
\code{eval\_panel} & Panel ($N{=}50$, $T{=}10$) & 500 &
  Firm and year FEs; $\beta_{\text{value}} = 0.1$, $\beta_{\text{capital}} = 0.05$ \\
\code{eval\_timeseries} & Time series & 200 &
  AR(2) with $\phi_1{=}0.6$, $\phi_2{=}{-}0.2$; trend; seasonal \\
\code{eval\_treatment} & Treatment & 2000 &
  ATT${} = 3.0$; confounding via $x_1$, $x_2$; 2-period DiD structure \\
\code{eval\_messy} & Messy data & 300 &
  Coded names; $-99$ sentinels; \code{"N/A"} strings; mixed date formats \\
\code{eval\_survey} & Survey & 400 &
  Ordinal, binary, count outcomes; logit/probit/Poisson DGPs \\
\bottomrule
\end{tabularx}}
\caption{Synthetic evaluation datasets. All datasets generated with
\code{set.seed(42)} in \proglang{R}; true parameter values are documented
in \code{PROTOCOL.md}.}
\label{tab:e2e-datasets}
\end{table}

\subsection{Test design}

Table~\ref{tab:e2e-tests} summarizes the test structure. Each of 32~core tests is written at three \emph{clarity levels}: precise (names the exact method and all parameters), moderate (describes the goal without naming the method), and vague (loose natural language). This yields 96 single-turn prompts.

\begin{table}[htbp]
\centering
{\small
\begin{tabular}{lrrr}
\toprule
Category & Tests & Clarity levels & Total prompts \\
\midrule
Regression          & 5 & 3 & 15 \\
Panel data          & 4 & 3 & 12 \\
Causal inference    & 5 & 3 & 15 \\
Time series         & 4 & 3 & 12 \\
Hypothesis testing  & 4 & 3 & 12 \\
Discrete choice     & 3 & 3 &  9 \\
Machine learning    & 3 & 3 &  9 \\
Messy data          & 4 & 3 & 12 \\
\midrule
\textbf{Total}      & \textbf{32} & & \textbf{96} \\
\bottomrule
\end{tabular}}
\caption{Test categories and counts. Full prompts for all 96~tests are in
\code{test\_cases.json}.}
\label{tab:e2e-tests}
\end{table}

\subsection{Scoring rubric}

Each prompt is scored on four dimensions (Table~\ref{tab:e2e-rubric}). A prompt is classified as \emph{adequate} if it scores $\geq 62.5\%$ of the applicable maximum (5/8 for numeric tasks, 4/6 when numerical correctness is N/A).

\begin{table}[htbp]
\centering
{\small
\begin{tabular}{lp{9cm}}
\toprule
Dimension (0--2 each) & Scoring criteria \\
\midrule
Tool selection &
  2 = exact correct tool; 1 = acceptable alternative; 0 = wrong tool or no tool call \\
Parameter extraction &
  2 = all parameters correct; 1 = core parameters correct, optional missing;
  0 = wrong core parameters \\
Numerical correctness &
  2 = within tolerance of true DGP values; 1 = correct sign and magnitude;
  0 = wrong; N/A for non-numeric tasks \\
Interpretation quality &
  2 = accurate with context; 1 = superficial but correct; 0 = misleading \\
\bottomrule
\end{tabular}}
\caption{End-to-end scoring rubric. Maximum 8 points for numeric tasks, 6
for non-numeric; the adequate threshold is $\geq 62.5\%$ of the applicable
maximum.}
\label{tab:e2e-rubric}
\end{table}

\subsection{Results by category}

Table~\ref{tab:e2e-category} shows the adequate rate by test category and model.  All scores use auto-generated tool schemas from the MCP router and the v2 evaluation harness with corrected parameter name matching. Time series (83--100\%) and hypothesis testing (75--100\%) score highest, followed by ML tasks (67--89\%), owing to simpler parameter schemas. Discrete choice (44--100\%), panel data (50--100\%) and causal inference (53--93\%) show the widest variation, the last reflecting the difficulty of distinguishing between IPW, matching, and DiD designs. Llama~4~Scout is weakest on regression (33\%) and messy data (25\%), where it often runs no tool (Section~\ref*{sec:evaluation}).

\begin{table}[htbp]
\centering
{\small
\begin{tabular}{lrrrrrr}
\toprule
Category & \rotatebox{60}{GPT-4.1 Mini} & \rotatebox{60}{Sonnet 4.6} & \rotatebox{60}{Haiku 4.5} & \rotatebox{60}{Ministr.\ 3B} & \rotatebox{60}{Gemini 2.5 Fl.} & \rotatebox{60}{Llama 4 Sc.} \\
\midrule
Hypothesis testing  &  92 &  92 & 100 &  83 & 100 &  75 \\
Time series         & 100 &  92 & 100 & 100 &  83 &  83 \\
Causal inference    &  93 &  80 &  87 &  87 &  53 &  73 \\
Panel data          &  92 &  75 & 100 &  92 &  50 &  50 \\
ML                  &  89 &  89 &  89 &  67 &  89 &  67 \\
Discrete choice     &  78 &  78 & 100 &  78 &  44 &  44 \\
Regression          &  80 &  87 &  87 &  80 &  80 &  33 \\
Messy data          &  92 & 100 &  92 &  83 &  75 &  25 \\
\bottomrule
\end{tabular}}
\caption{Adequate rate (\%) by category and model. Adequate $= \geq
62.5\%$ of maximum score per prompt. Each category has 9--15 prompts (3
clarity levels per test case). Tool definitions auto-generated from MCP
router schemas (119 Tier-1 tools).}
\label{tab:e2e-category}
\end{table}

\subsection{Chrome multi-turn evaluation details} \label{app:e2e-chrome}

The Chrome-based evaluation drives the deployed \pkg{Dioxus} web frontend through automated browser interaction, testing the full pipeline including SSE streaming, session state management, and multi-turn context.  The web frontend and a release build of the backend were served from tag \code{v0.7.2}; the model was reached through OpenRouter at the web interface's default temperature (0.7), each conversation started in a new session, and all eight ran on one build without changes in between.  Each turn was scored on the rubric of Table~\ref{tab:e2e-rubric} by an LLM rater (Claude Opus~5.5), and every number in the replies was checked against \proglang{R}.  The author reviewed the scores and agrees with them; the scores, the full replies and the tool calls with their arguments are in the replication materials, so the scoring can be re-examined.  Eight conversations with Claude Sonnet~4.6 cover the following workflows:

\begin{enumerate}
\item \textbf{MT1}: OLS regression $\to$ HC1 robust SEs $\to$ residual diagnostics (3 turns)
\item \textbf{MT2}: Panel data description $\to$ FE $\to$ Hausman test $\to$ RE (4 turns)
\item \textbf{MT3}: Time series description $\to$ stationarity tests $\to$ ARIMA $\to$ forecast (4 turns)
\item \textbf{MT4}: Naive OLS $\to$ DiD $\to$ balance check $\to$ IPW $\to$ comparison (5 turns)
\item \textbf{MT5}: Data quality assessment $\to$ sentinel replacement $\to$ renaming $\to$ regression (4 turns)
\item \textbf{MT6}: Survey data description $\to$ logit $\to$ ordered logit $\to$ negative binomial (4 turns)
\item \textbf{MT7}: OLS $\to$ diagnostic tests $\to$ specification choice (3 turns)
\item \textbf{MT8}: Cross-section OLS $\to$ panel FE $\to$ $R^2$ comparison (3 turns)
\end{enumerate}

\noindent Per-conversation scores, together with the workflow and turn count of each conversation, are reported in Table~\ref*{tab:e2e-chrome-mt} in the main article. Three of eight conversations achieve perfect scores (MT1, MT5, MT8).  The five imperfect conversations lose points to: causal reasoning in the treatment-effect comparison, where the model preferred the weighting estimates, which pool both periods, over the difference-in-differences estimate that recovers the true effect, after several ill-formed tool calls in the covariate balance check (MT4, $-5$); a re-estimation with classical instead of robust standard errors and an overstated reading of the Breusch-Pagan test (MT7, $-2$); and one imprecise statement each in the interpretation of the random-effects (MT2), ARIMA (MT3) and ordered logit (MT6) results. Every number reported in the 30 turns agrees with the \proglang{R} reference (\fct{lm}, \pkg{sandwich}, \pkg{lmtest}, \pkg{tseries}, \pkg{plm}, \fct{arima}, \fct{glm}, \pkg{MASS}). Two turns (MT1 turn~2, MT5 turn~4) call no tool because the requested change was already in place; we score them as correct, and scoring them as failed tool calls would give 226/240 (94.2\%). Three prompts were sent with one or two stray trailing characters by the browser automation (recorded in the results file); none changed the model's action. An earlier run on a pre-release development state of version 0.1.0 (9~April~2026), whose results remain in the replication materials, scored 235/240 (97.9\%); it lost a point in MT6 to a defect of the ordered logit that version 0.4.0 fixed.

Table~\ref{tab:e2e-dimensions} reports per-dimension averages across the 30 turns. Numerical correctness is perfect; seven of the ten lost points come from interpretation (1.77/2.00); the other three, in tool selection (1.97/2.00) and parameter extraction (1.93/2.00), were lost in MT4 and MT7.

\begin{table}[htbp]
\centering
{\small
\begin{tabular}{lrrr}
\toprule
Dimension & Average & Max & Perfect (\%) \\
\midrule
Tool selection & 1.97 & 2.00 & 98 \\
Parameter extraction & 1.93 & 2.00 & 97 \\
Numerical correctness & 2.00 & 2.00 & 100 \\
Interpretation & 1.77 & 2.00 & 88 \\
\bottomrule
\end{tabular}}
\caption{Per-dimension scoring averages: Chrome multi-turn evaluation.
Averages across 30 turns in 8 multi-turn conversations. Claude
Sonnet~4.6 via Chrome frontend.}
\label{tab:e2e-dimensions}
\end{table}

\subsection{Supplementary materials}

{\sloppy The complete evaluation materials are in \code{paper/code/e2e\_eval/}: \code{PROTOCOL.md} (full protocol), \code{test\_cases.json} (all prompts with expected tools and parameters), \code{generate\_datasets.R} (dataset DGPs), \code{run\_evaluation.py} (automated evaluation harness), \code{generate\_e2e\_figures.R} (figure and table generation from results), and \code{results/} (raw scoring data in JSON format for all six models, plus Chrome multi-turn results).\par}

\end{document}